\documentclass[aps,prl,twocolumn,groupedaddress]{revtex4-2}

\usepackage{amsmath}
\usepackage{amssymb}
\usepackage{amsfonts}
\usepackage[dvipsnames]{xcolor}
\usepackage{hyperref}
\hypersetup{
	pdftex,
	pdfstartview=FitH,
	bookmarksnumbered=true,
	pagebackref,
	colorlinks,
	breaklinks,
	urlcolor=Maroon,
	linkcolor=Maroon,
	citecolor=Bittersweet
}
\usepackage{graphicx}
\DeclareGraphicsExtensions{.pdf,.png,.jpg,.mps}
\usepackage{tikz}
\usetikzlibrary{matrix,decorations.pathmorphing,decorations.markings,arrows,positioning,intersections,mindmap,backgrounds}
\usetikzlibrary{positioning,calc}

\usepackage{booktabs}
\usepackage[caption=false,labelformat=simple]{subfig}

\usepackage{physics}
\usepackage{diagbox}

\usepackage{lmodern}
\usepackage{scalerel,accents,trimclip}
\usepackage{CJK}

\usepackage{shuffle}
\usepackage{cleveref}
\crefname{figure}{Fig.}{Figs.}
\Crefname{figure}{Figure}{Figures}
\crefname{equation}{Eq.}{Eqs.}
\Crefname{equation}{Equation}{Equations}
\crefname{table}{Table}{Tables}
\Crefname{table}{Table}{Tables}
\crefname{section}{Sec.}{Secs.}
\Crefname{section}{Section}{Sections}
\crefname{appendix}{Sec.}{Secs.}
\Crefname{appendix}{Section}{Sections}

\usepackage{MorrisIn,lettrine,Romantik}

\DeclareRobustCommand{\added}[1]{#1}
\newcommand{\D}{\mathcal{D}}
\newcommand{\De}{\Delta}

\begin{document}

	\begin{CJK*}{UTF8}{gbsn}

    \title{%
    Spontaneous Symmetry Breaking on Quantum Impurities\\ in Critical Heisenberg Magnets}

    \author{Meng Cheng (程蒙){$^1$}}
    \email{m.cheng@yale.edu}
    \author{Jiechao Feng (冯杰超){$^2$}}
    \email{jiechao\_feng@berkeley.edu}
    \author{Wei Li (李伟){$^1$}}
    \email{wei.li.wl625@yale.edu}
    \author{Ian Moult{$^1$}}
    \email{ian.moult@yale.edu}
    \author{Gordon Rogelberg{$^1$}}
    \email{gordon.rogelberg@yale.edu}
	\author{Bo Wang (王波){$^1$}}
    \email{bo.x.wang@yale.edu}
    \author{Taige Wang (王泰戈){$^{3,4}$}}
    \email{taige\_wang@fas.harvard.edu}
	\affiliation{{$^1$}Department of Physics, Yale University, New Haven, CT 06511}
    \affiliation{{$^2$}Graduate Group in Applied Science \& Technology, University of California, Berkeley, CA 94720}
    \affiliation{{$^3$}Department of Physics, Harvard University, Cambridge, MA 02138}
    \affiliation{{$^4$}Material Research Laboratory, Massachusetts Institute of Technology, Cambridge, MA 02139}

\date{\today}

\begin{abstract}
We show that an easy-axis impurity in a two-dimensional quantum critical Heisenberg magnet spontaneously breaks its $\mathbb{Z}_2$ symmetry. We extend the endpoint bootstrap to include domain walls as external operators. Under conservative gap assumptions supported by fuzzy-sphere spectra, we prove that the lowest domain-wall operator is irrelevant. Additionally, we perform fuzzy-sphere and Monte Carlo simulations, which provide a consistent picture of spontaneous symmetry breaking. This provides an experimentally accessible example of spontaneous symmetry breaking by a single impurity in a quantum critical medium.
%Our results show that impurities in critical Heisenberg magnets provide a simple, experimentally realizable, 

%example of spontaneous symmetry breaking in a one-dimensional sub-system.
%Fuzzy-sphere extrapolations based on conformal perturbation theory give $\Delta_W=1.035$--$1.11$. Monte Carlo simulations demonstrate the impurity order.
\end{abstract}

\maketitle

\end{CJK*}

\lettrine[lines=3]{I}{mpurities} probe quantum matter through their response to the surrounding medium~\cite{Koepsell:2018fmt,Ji:2021xyg,Sachdev:1999qi,Hoglund:2007}. At a bulk quantum critical point, a localized impurity may itself develop order. Its worldline extends along imaginary time, where critical bulk fluctuations mediate interactions that decay as a power law. These interactions can sustain a persistent impurity moment~\cite{Dyson:1969,Thouless:1969,Anderson:1970,Leggett:1987}. For an impurity with an easy axis, this would mean spontaneously selecting one of two opposite orientations while the bulk remains critical.

In a critical Ising medium, numerical and bootstrap studies find that domain walls destabilize the ordered impurity built from opposite pinning conditions~\cite{Zhou:2023fqu,Lanzetta:2025endpoint}. Numerical results indicate the same instability for a planar bulk order parameter~\cite{Yang:2026ON,Furuta:2026xnz}. Perturbative calculations suggest that increasing the number of components of the bulk order parameter suppresses easy-axis domain walls~\cite{Cuomo:2024cusp}. Recent fuzzy-sphere calculations favor impurity order in the case of easy-axis pinning defects in the $O(3)$ model~\cite{Yang:2026ON,Furuta:2026xnz}. However, the near-marginal domain-wall operator makes the stability conclusion sensitive to the extrapolation of finite-size effects~\cite{Yang:2026ON}. The $O(3)$ case thus combines a delicate stability problem with a direct connection to conventional quantum magnets.

This physical connection makes resolving the near-marginal case especially consequential. The corresponding Heisenberg criticality is described by the three-dimensional $O(3)$ Wilson--Fisher CFT, which governs conventional quantum N\'eel transitions in two-dimensional antiferromagnets. Quantum gas microscopes resolve spin correlations in Hubbard antiferromagnets at low temperatures~\cite{Mazurenko:2017afm,Xu:2025nvo}, while Rydberg tweezer arrays allow local control of individual spins~\cite{Bornet:2024sjy}. Establishing impurity order in this setting would therefore provide a concrete experimental target.

\begin{figure}[t]
    \centering
    \includegraphics[width=\linewidth]{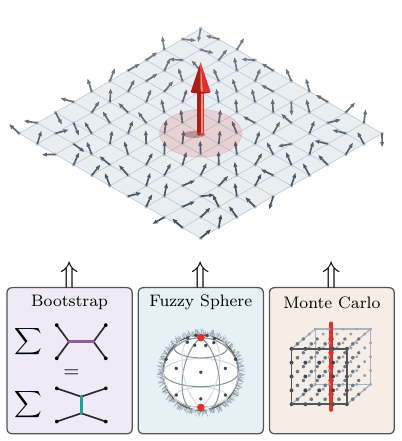}
    \caption{An easy-axis impurity in a critical magnet, studied through the bootstrap, fuzzy-sphere spectra, and Monte Carlo simulations.}
    \label{fig:intro}
\end{figure}

In this Letter, we show that an easy-axis impurity in the critical $O(3)$ model orders. We extend the endpoint bootstrap~\cite{Lanzetta:2025endpoint} to include domain walls as external operators and constrain the scaling dimension $\De_W$ of the leading operator that reverses the pinning direction. The resulting allowed region associated with the pinning defect lies entirely within $\De_W>1$, making these reversals irrelevant. We extend fuzzy-sphere spectra \cite{Yang:2026ON} to larger sizes to test the assumed gaps and identify the physical defect within this region, while Monte Carlo simulations provide a direct test of impurity ordering.
\newpage
\noindent{\bf Line defect system.} We consider the three-dimensional critical $O(3)$ model with a magnetic field supported on a straight line,
\begin{equation}\label{eq:action}
S=S^{\rm CFT}_{O(3)}
+h\int d\tau\,\phi_3(\tau,\vec x_\perp=0).
\end{equation}
The line flows to the pinning defects $\D_\pm$ oriented along $\pm n$, with $n=e_3$~\cite{Cuomo:2021kfm,Gimenez-Grau:2022czc,Bianchi:2022sbz,Pannell:2023pwz,Belton:2025hbu}. $\D_0$ denotes the trivial line. The pinning defects preserve the internal subgroup $O(2)_n$ fixing $n$ and the transverse rotations and reflections $O(2)_\perp$.

\begin{figure}[t]
\centering
\begin{tikzpicture}[scale=0.95]
  \draw[densely dotted, line width=0.9pt, gray] (0,0) -- (1.3,0);
  \draw[line width=2.2pt, color=Red] (1.3,0) -- (3.3,0);
  \draw[line width=2.2pt, color=MidnightBlue] (3.3,0) -- (5.3,0);
  \draw[densely dotted, line width=0.9pt, gray] (5.3,0) -- (8.4,0);
  \foreach \x/\l in {1.3/E,3.3/W,5.3/{\bar E_-}} {\fill (\x,0) circle (2.3pt); \node[above=3pt] at (\x,0) {$\l$};}
  \draw[line width=0.8pt] (6.65,-0.1) -- (6.85,0.1) (6.65,0.1) -- (6.85,-0.1);
  \node[above=3pt] at (6.75,0) {$\phi,\ s,\ Q$};
  \node[below=3pt] at (0.6,0) {$\D_0$};
  \node[below=3pt] at (2.3,0) {$\D_+$};
  \node[below=3pt] at (4.3,0) {$\D_-$};
  \node[below=3pt] at (6.1,0) {$\D_0$};
\end{tikzpicture}
\caption{Operators on a worldline. The pinning field points along $+n$ on $\D_+$ and along $-n$ on $\D_-$, and vanishes on $\D_0$. The endpoint $E$ and the domain wall $W$ sit at the junctions. $\bar E_-$ is the image of $\bar E$ under $n\to-n$. The bulk operators $\phi$, $s$, $Q$ are inserted on $\D_0$.}
\label{fig:line}
\end{figure}
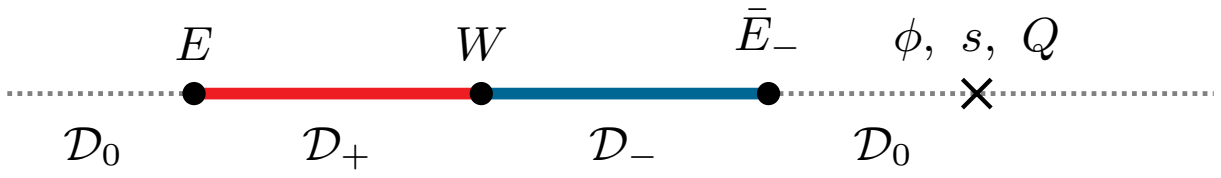

\Cref{fig:line} illustrates the operators joining these defects. The lowest endpoint $E$ joins $\D_0$ to $\D_+$, while the lowest domain wall $W$ joins $\D_+$ to $\D_-$. Such defect-changing operators are also constrained by general bounds on cusps~\cite{Lanzetta:2026pvr,Lanzetta:2026ogn}. Their dimensions are $\Delta_E$ and $\Delta_W$. Reversing the junctions gives $\bar E$ and $\bar W$, with the same dimensions. The reflection $n\to-n$ maps $E,\bar E$ to $E_-,\bar E_-$, so $\bar E_-$ joins $\D_-$ to $\D_0$. Insertions on $\D_0$ are ordinary bulk operators. We use $\phi=\phi_3$, $s$, and $Q=\sqrt{3/2}\,t_{33}$, where $\phi_a$, $s$, and $t_{ab}$ are the lowest bulk scalar primaries in the internal vector, singlet, and traceless rank-two representations, respectively. The normalization of $Q$ gives a unit two-point function. All operators used below are singlets under $O(2)_n\times O(2)_\perp$, including reflections.

\begin{figure}[t]
\centering
\subfloat[$O(1)$, $\Delta_W<1$]{\includegraphics[scale=0.965]{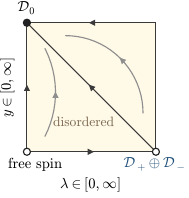}}\hfill
\subfloat[$O(3)$, $\Delta_W>1$]{\includegraphics[scale=0.965]{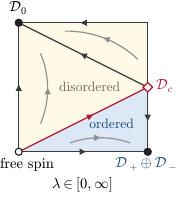}}\hfill
\subfloat[$g$-function]{\includegraphics[scale=0.965]{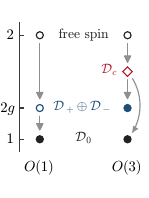}}
\caption{Schematic RG flows of an easy-axis impurity spin in the critical (a) $O(1)$ and (b) $O(3)$ models, with coupling $\lambda$ to the bulk and spin-flip fugacity $y$. Filled and open symbols are stable and unstable fixed points. In (b) the red phase boundary flows into the critical point $\D_c$. (c) The fixed points ordered by their $g$-function, which decreases along RG flows.}
\label{fig:phase}
\end{figure}

The normalization of correlators containing a pinning defect is characterized by its $g$-function,
\begin{equation}\label{eq:g}
g=Z_{++}/Z_{00},
\end{equation}
where $Z_{++}$ is the partition function on $S^3$ with $\D_+$ along a great circle, and $Z_{00}$ is the partition function without a defect. With correlators normalized by $Z_{00}$, the identity on $\D_\pm$ has expectation value $g$, giving the weight $1/g$ for identity exchange in the crossing equations~\cite{Lanzetta:2025endpoint}. The flow $\D_0\to\D_\pm$ implies $g<1$ by the $g$-theorem~\cite{Cuomo:2021rkm}.

An easy-axis impurity spin $\sigma=\pm1$ coupled to the bulk through $\lambda\int d\tau\,\sigma(\tau)\phi_3(\tau,0)$ reduces to \cref{eq:action} with $h=\pm\lambda$ between spin flips. The candidate ordered fixed point of an easy-axis impurity is $\D_+\oplus\D_-$, whose two components represent the spontaneously chosen pinning orientations~\cite{Aharony:2022ntz,Lanzetta:2025endpoint}. Its operator spectrum decomposes into
\begin{align}
    \mathcal H^{++}\oplus\mathcal H^{+-} \oplus\mathcal H^{-+}\oplus\mathcal H^{--},
\end{align}
where $\mathcal H^{ab}$ contains junctions from $\D_a$
to $\D_b$. At this fixed point a spin flip is a domain wall, so spin flips with fugacity $y$ add the exchange-even term
\begin{equation}\label{eq:fugacity}
\delta S=y\int d\tau\,(W+\bar W),
\end{equation}
so $y$ has scaling dimension $1-\Delta_W$ and flows as $dy/d\ell=(1-\Delta_W)\,y+O(y^3)$, with $\ell$ the logarithm of the length scale. Stability against perturbations preserving $O(2)_n\times O(2)_\perp$ and the exchange symmetry $n\to-n$ requires the lowest nontrivial singlets in both the ordinary line sectors and the domain-wall sectors to have dimensions greater than one. Fuzzy-sphere calculations place the lowest nontrivial singlet in $\mathcal H^{++}$ and $\mathcal H^{--}$ at $\Delta_{\rm line}\simeq1.6>1$~\cite{Yang:2026ON}. With this input, stability reduces to the relevance of $W$ in \cref{eq:fugacity}. For $\Delta_W>1$, a small domain-wall fugacity $y$ flows to zero and the ordered phase is stable. For $\Delta_W<1$, domain walls proliferate and destabilize it. A weak easy-axis anisotropy is itself irrelevant on the trivial line $\D_0$, because it couples to $s$ and $Q$, whose dimensions exceed one. The impurity therefore orders only when the anisotropy is strong enough, beyond the transition $\D_c$ in \cref{fig:phase}(b). \Cref{fig:phase} sketches the resulting RG flows of an easy-axis impurity spin in the critical Ising and $O(3)$ models. Existing finite-size estimates place $\Delta_W$ close to one~\cite{Yang:2026ON}, motivating a more precise determination of its relevance.

\vspace{0.8em}

\begin{figure}[t]
    \centering
    \includegraphics[width=\linewidth]{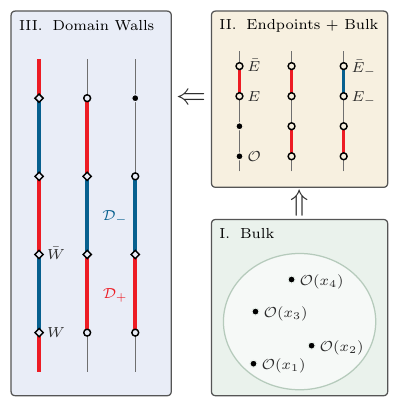}
    \caption{Our bootstrap system. We start with precise bulk data in the $O(3)$ model obtained from Ref.~\cite{Chester:2020iyt}. These data feed into the endpoint system with no domain walls to bound dimensions of endpoint operators $\{E,\bar{E}, E_-,\bar{E}_-\}$. The final domain wall system uses data from endpoints and bulk to bound defect-changing operators $\{W,\bar{W}\}$ that separate domains $\{\mathcal{D}_+,\mathcal{D}_-\}$. }
    \label{fig:bootstrapsystem}
\end{figure}

\noindent{\bf Bootstrap method.}
We determine that $\Delta_W>1$ with the conformal bootstrap, which constrains systems of four-point functions through crossing symmetry and unitarity of their operator product expansions (OPEs)~\cite{Poland:2018epd,Chester:2020iyt}. We extend the collinear endpoint bootstrap~\cite{Lanzetta:2025endpoint} by including the lowest defect-changing (or domain-wall) operator $W$ in the bootstrap system. The motivation is that bootstrapping correlators of endpoints alone yields only an upper bound on $\Delta_W$. Since our goal is to prove $\Delta_W>1$, we add the domain-wall operators $W$ and $\bar W$ as external operators and impose gaps in the defect spectra, which allows us to establish lower bounds. \Cref{fig:bootstrapsystem} provides an overview for our bootstrap setup. The external operators in our bootstrap system are
\begin{align*}
&\text{Bulk operators:~}\{\phi,s,Q\} \, , \\
&\text{Defect operators:~}\{E,\bar{E},W,\bar{W}\} \, .
\end{align*}
The bulk OPEs are
\begin{equation}
\begin{aligned}
\phi\times\phi &\subset \mathcal B_0^+\cup\mathcal B_2^+,&
\quad s\times s &\subset \mathcal B_0^+,\\
Q\times Q &\subset \mathcal B_0^+\cup\mathcal B_2^+\cup\mathcal B_4^+,&
\quad \phi\times s &\subset \mathcal B_1,\\
\phi\times Q &\subset \mathcal B_1\cup\mathcal B_3,&
\quad s\times Q &\subset \mathcal B_2,
\end{aligned}
\label{eq:prl-ope-rules}
\end{equation}
where $\mathcal B_j^{\pm}$ contains the bulk primaries of $O(3)$ rank $j$
with parity $\pm$ under the longitudinal reflection $\tau\to-\tau$, and
$\mathcal B_j=\mathcal B_j^+\cup\mathcal B_j^-$. For the defect operators,
\begin{equation}
\begin{aligned}
E\times\bar E &\subset \textstyle\bigcup_{j\geq0}\mathcal B_j^+, &
A\times E &\subset \mathcal H^{0+},\\
\bar E\times E &\subset \mathcal H^{++}_+, &
E\times W &\subset \mathcal H^{0-},\\
W\times\bar W &\subset \mathcal H^{++}_+, &
\bar E\times E_- &\subset \mathcal H^{+-}_+ ,
\end{aligned}
\label{eq:prl-line-ope-rules}
\end{equation}
where $A\in\{\phi,s,Q\}$. Here $\mathcal H^{ab}$ is as above with $a,b\in\{0,+,-\}$, so $\mathcal H^{0\pm}$ contains the endpoints. The subscript $+$ denotes the subspace even under $\tau\to-\tau$, combined with $n\to-n$ on $\mathcal H^{+-}$.

Since we restrict to line kinematics, each reduced four-point
function $G_{1234}(\chi)$ only depends on a single cross ratio $\chi$. Schematically, combining the crossing equation of each four-point function with its OPE expansion gives the bootstrap equation
\begin{align*}
\sum_{\mathcal O} C_{12,34}^{\mathcal O}
 f_{h_{\mathcal O},\chi}^{\Delta_{12},\Delta_{34}} =\frac{\chi^{\Delta_1+\Delta_2}}{(1-\chi)^{\Delta_2+\Delta_3}}\sum_{\mathcal O} C_{41,23}^{\mathcal O}
 f_{h_{\mathcal O},1-\chi}^{\Delta_{41},\Delta_{23}},
\end{align*}
where $f^{\Delta_{12},\Delta_{34}}_{h_{\mathcal{O}},\chi}$ is the $SL(2,\mathbb{R})$ block.
With the normalization of \cref{eq:g}, the identity enters with weight $1$ on $\D_0$ and $1/g$ on $\D_\pm$, and is absent from $\mathcal H^{+-}$ and $\mathcal H^{0+}$. The correlators listed in the Supplemental Material yield 37 such equations. Grouping the OPE coefficients of each exchanged primary into a vector $\boldsymbol\lambda$ and defining the OPE matrix $P=\boldsymbol\lambda\boldsymbol\lambda^{\mathsf T}$, we collect all the bootstrap equations into the compact form
\begin{equation}
\begin{aligned}
0={}&\vec V_{\mathbf{1}}^{00}+\frac{1}{g}\vec V_{\mathbf{1}}^{++} +\sum_{\mathcal S}\sum_{\mathcal O\in\mathcal S}'
\operatorname{Tr}\!\left(P_{\mathcal O}^{\mathcal S}\vec V_{\mathcal S}\right).
\end{aligned}
\label{eq:prl-bootstrap}
\end{equation}
The sum runs over the sectors allowed by \cref{eq:prl-ope-rules,eq:prl-line-ope-rules}. Each component of $\vec V$ is a matrix of crossing combinations of blocks, with arguments $(h,\chi)$ suppressed. The block decomposition and full expansion are given in \cref{app:bootstrap} of the Supplemental Material.

\begin{figure*}[t]
\centering
\includegraphics[width=\textwidth]{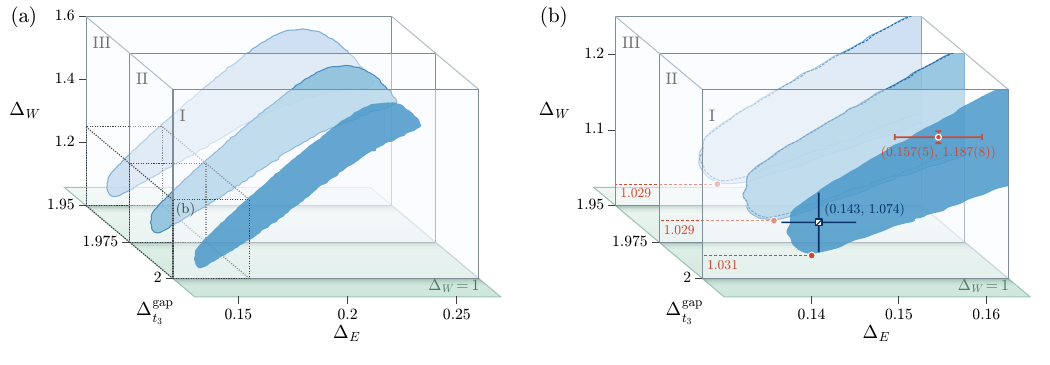}
\caption{Allowed regions at $\Lambda=45$ under the assumptions of \cref{tab:assump}, with the threshold of the $n$-odd bulk spectrum seen by $E\bar E$ set to $\Delta^{\rm gap}_{t_3}=2$ (I, front), $1.975$ (II) and $1.95$ (III, back). Panel (a) shows the whole island and panel (b) enlarges its left end, marked by the dotted box in (a). The floor is the plane $\Delta_W=1$. Each region is built from the Delaunay triangulation of the points with a known status at $\Lambda=45$. In (b) the dashed curves on the two rear slices repeat the boundary of the $\Delta^{\rm gap}_{t_3}=2$ region, and the red dots mark the lowest point of each region. \added{On the front slice, the red point with error bars is the Monte Carlo estimate $(\Delta_E,\Delta_W)=(0.157(5),1.187(8))$, and the hatched square with dark blue bars is the fuzzy-sphere estimate of \cref{fig:fuzzymain}, $\Delta_E=0.139$--$0.148$ and $\Delta_W=1.035$--$1.110$.}} \label{fig:stack}
\end{figure*}

We require $P_{\mathcal O}^{\mathcal S}\succeq0$ for every operator allowed in each sector: the isolated operators $\phi,s,Q,E,W$ and the stress tensor at their dimensions, $t_4$ in its window, and continua above the gaps of \cref{tab:assump}, where $t_j$ denotes the lowest bulk scalar primary of internal $O(3)$ rank $j$. The $g$-theorem, $g\le1$, enters as $1/g=1+\delta$ with $\delta\ge0$. A point $(\Delta_E,\Delta_W)$ is therefore excluded if a linear functional $\alpha$ exists with
\begin{equation}
\begin{gathered}
\alpha\big[\vec V_{\mathbf 1}^{00}+\vec V_{\mathbf 1}^{++}\big]=1,\qquad
\alpha\big[\vec V_{\mathbf 1}^{++}\big]\ge0\ \ (g\le1),\\
\alpha\big[\vec V_{\rm ext}\big]\succeq0,\qquad\alpha\big[\vec V_{T}\big]\succeq0,\\
\alpha\big[\vec V_{t_4}(h)\big]\succeq0\ \ \text{for}\ \ 2.95\le h\le2.9906,\\
\alpha\big[\vec V_{\mathcal S}(h)\big]\succeq0\ \ \text{for}\ \
\begin{cases}
h\ge\Delta_{\rm line} & \text{in }\mathcal H^{++},\\
h\ge\Delta_{E'} & \text{in }\mathcal H^{0+},\\
h\ge\Delta_{W'} & \text{in }\mathcal H^{+-},\\
h\ge\Delta_{t_3} & \text{in }\mathcal B^+_{j\,{\rm odd}},\\
h\ge3 & \text{in }\mathcal B^+_{j\,{\rm even}},\\
h\ge2 & \text{in }\mathcal B^-_{j},
\end{cases}
\end{gathered}
\label{eq:prl-positivity}
\end{equation}
with the gaps of \cref{tab:assump}, discussed below. Here $\vec V_{\rm ext}$ is the shared matrix of the external operators $\phi,s,Q,E,W$ at their dimensions, $\vec V_T$ that of the stress tensor at $h=3$, and $\vec V_{t_4}$ that of $t_4$, which couples only to $E\bar E$ and $QQ$, within its window. The functionals $\alpha$ we use are linear combinations of derivatives at $\chi=1/2$,
\begin{equation*}
\alpha\big[\vec F\,\big]=\sum_{n=0}^{\Lambda}\vec\alpha_n\cdot\partial_\chi^n\vec F(\chi)\Big|_{\chi=1/2}.
\end{equation*}
We search for $\vec\alpha_n$ using SDPB~\cite{Simmons-Duffin:2015qma,Landry:2019qug}.
\begin{table}[t]
\caption{Assumptions on the spectrum. The primed operators are the next ones with the quantum numbers of $E$ and $W$, and $\Delta_{\rm line}$ is the lowest nontrivial $O(2)$-singlet dimension on $\D_\pm$. The estimates of the defect quantities are listed in the Supplemental Material. The values of $t_3$ and $t_4$ come from Ref.~\cite{Hasenbusch:2011zwv}.}
\label{tab:assump}
\begin{ruledtabular}
\begin{tabular}{lll}
observables & gap assumption & estimate\\\hline
line & $\Delta_{\rm line}\ge1.40$ & $1.60$--$1.65$\\
endpoint & $\Delta_{E'}\ge1.65$ & $1.99$--$2.07$\\
domain wall & $\Delta_{W'}\ge2.40$ & $2.88$--$2.93$\\
bulk, $n$-odd & $\Delta_{t_3}\ge\Delta^{\rm gap}_{t_3}=\{2,1.975,1.95\}$ & $2.0384(10)$\\
bulk, $n$-even & $\Delta_{t_4}\in[2.95,2.9906]$ & $2.987(4)$\\
$g$-function & $g\le1$ & $0.52$--$0.55$
\end{tabular}
\end{ruledtabular}
\end{table}

\vspace{0.8em}
\noindent{\bf Island under gap assumptions.} Without further input, the system in \cref{eq:prl-bootstrap} allows a wedge in the $(\Delta_E,\Delta_W)$ plane that opens towards large $\Delta_E$. Its upper edge is close to $\Delta_W=7.8\,\Delta_E$ and is already fixed by the equations without $W$. We impose the spectral conditions of \cref{tab:assump}. The first three are gaps above the leading operators in the three defect sectors: the singlet line operators on $\D_\pm$, the endpoints, and the domain walls. The fourth says that, among the bulk operators exchanged in $E\times\bar E$, the only one odd under $n\to-n$ below $\Delta^{\rm gap}_{t_3}$ is $\phi$. In $O(3)$ the next such operator is $t_3$ with $\Delta_{t_3}=2.0384(10)$~\cite{Hasenbusch:2011zwv}. The fifth isolates $t_4$ within the bounds of Refs.~\cite{Hasenbusch:2011zwv,Chester:2020iyt}. The last column lists independent estimates. The defect operators derived from the fuzzy sphere will be discussed later.

\Cref{fig:stack} shows the allowed region at $\Lambda=45$ for $\Delta^{\rm gap}_{t_3}=2$, $1.975$ and $1.95$, and \cref{fig:slices}(a) in the Supplemental Material shows the plane at $\Lambda=31$ under these assumptions. The allowed points form a narrow band from $(\Delta_E,\Delta_W)\simeq(0.14,1.03)$ to $(0.243,1.49)$. The lower end of this band is the central result. Changing the threshold $\Delta^{\rm gap}_{t_3}=2$ to $1.975$ and $1.95$ moves the lowest allowed $\Delta_W$ from $1.031$ to $1.029$. Varying the bulk data of Refs.~\cite{Chester:2020iyt,Hasenbusch:2011zwv} within their uncertainties moves it by at most a few times $10^{-3}$. Under the assumptions of \cref{tab:assump} the bootstrap therefore bounds $\Delta_W\geq1.029$ on the whole island. The domain wall is irrelevant, and the ordered impurity $\D_+\oplus\D_-$ is stable against the proliferation of domain walls.

\vspace{0.8em}
\noindent{\bf Spectra from the fuzzy sphere.} We use the fuzzy-sphere realization of the critical $O(3)$ model~\cite{Zhu:2022gjc,Hu:2023ghk,Guo:2025odn,Dey:2025zgn,Yang:2026ON} to test the bootstrap gap assumptions and identify the physical pinning defect. In radial quantization, equal, opposite, and single-pole pinning give the ordinary line, domain-wall, and endpoint spectra, respectively. We perform exact diagonalization (ED) up to $N_m=12$ orbitals at five couplings $U_1$ along the estimated bulk critical line and extend the spectra to $N_m=16$ at three of these points using DMRG~\cite{Zhai:2023block2}. The leading defect singlet, $\Delta_{\rm line}\simeq1.6$, gives slow corrections $\propto N_m^{-0.3}$. At first order in conformal perturbation theory~\cite{Lao:2023zis,Lauchli:2025cpt}, an observable $X$ and the finite-size deviations $\delta P_j$ of protected quantities, such as the conserved bulk current, defect tilt, and descendant spacings, shift linearly with the same couplings. If the $\delta P_j$ span these corrections, eliminating the couplings gives
\begin{equation}
X(N_m,U_1)=X_{\rm CFT}+\sum_j\kappa_j\,\delta P_j(N_m,U_1),
\label{eq:regression}
\end{equation}
where $X$ may be a scaling dimension or $g$, and $X_{\rm CFT}$ is its CFT value. The fits combine system sizes and pinning-field deformations and are ranked by the extrapolated deviations of protected quantities omitted from the fit. The construction and checks are detailed in the Supplemental Material.
\begin{figure}[t]
\centering
\includegraphics[width=\columnwidth]{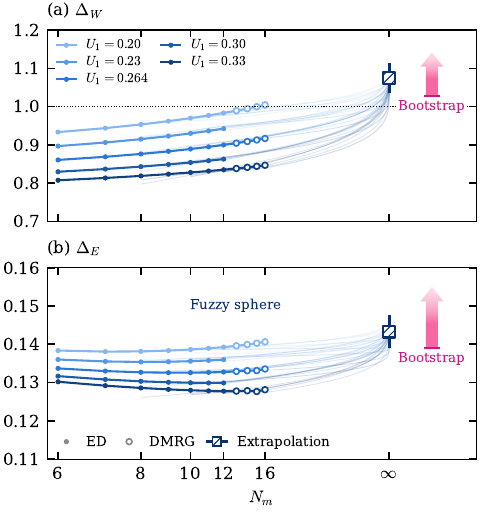}
\caption{Fuzzy-sphere levels of (a) the domain wall and (b) the endpoint against $N_m$, at five points $U_1$ on the critical line. Filled circles are ED and open circles DMRG. At $N_m=\infty$ the dark blue bars show the regression on protected quantities, whose length covers the choice of model and the drift with the smallest size in the fit. The faint lines are the fifteen fits behind these bars at each $U_1$ to $N_m=\infty$. The magenta arrows show the bootstrap at $\Lambda=45$. Their lower ends are bounds set by excluded points, $\Delta_W\geq1.029$ on the whole island, and they fade upward because the upper ends are not bounds. The dotted line is $\Delta_W=1$.}
\label{fig:fuzzymain}
\end{figure}

Varying the protected quantities and the minimum size included in the fits gives $\Delta_E=0.139$--$0.148$ and $\Delta_W=1.035$--$1.110$, as shown in \cref{fig:fuzzymain}. These ranges describe the spread among fits, including the residual drift with the minimum size. The estimates overlap the bootstrap island, while the dimensions in the three defect sectors exceed the assumed gaps in \cref{tab:assump} by at least $0.2$. Together, these results support the spectral assumptions and the identification of the physical pinning defect with the bootstrap region within $\Delta_W>1$. Applying the same extrapolation to ground-state overlaps~\cite{Zhou:2023fqu}, we obtain $g=0.52$--$0.55$, compared with $g\simeq0.490$ in Ref.~\cite{Yang:2026ON}, which would give $2g<1$ and reverse the order of $\D_+\oplus\D_-$ and $\D_0$. Our estimate supports $2g>1$, as drawn in \cref{fig:phase}(c). Either way, the stability against infinitesimal domain-wall perturbations follows from $\Delta_W>1$.

\begin{figure}[t]
    \centering
    \includegraphics[width=\linewidth]{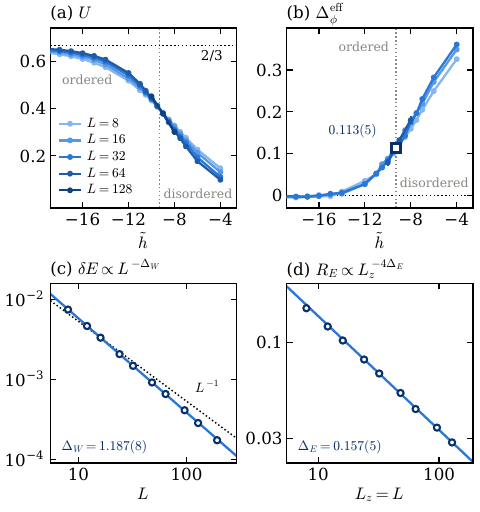}
    \caption{Monte Carlo results for the critical $O(3)$ model. (a) Binder cumulant $U$ of the defect magnetization against the anisotropy $\tilde h$ in \cref{eq:H_aniso} for $L_z=8L$. The vertical dotted line marks the crossing at $\tilde h_*=-9.3(1)$, and the horizontal dotted line marks $2/3$. (b) Effective dimension $\Delta_\phi^{\rm eff}$ from sizes $L$ and $2L$, with the colors of (a) for $L$ and the open square marking the transition at $\tilde h_*$. (c) Splitting $\delta E$ of the Ising defect line in \cref{eq:H_ising} at $K=0.6$ for $L_z=8L$. The dotted line is $L^{-1}$. (d) Endpoint ratio $R_E$ in \cref{eq:RE} from $H_\ell$ in \cref{eq:H_seg} for $L_z=L$. Solid lines in (c) and (d) are power laws, and the quoted dimensions include systematic errors.}
    \label{fig:o3_mc}
\end{figure}

\vspace{0.8em}
\noindent{\bf Monte Carlo.} We examine impurity ordering on a lattice and determine $\Delta_W$ and $\Delta_E$ without spectral gap assumptions using Monte Carlo simulations in the three-dimensional $O(3)$ universality class. Earlier quantum Monte Carlo work studied an explicit pinning field at the $O(3)$ transition of a bilayer antiferromagnet~\cite{ParisenToldin:2016szc}, while here the defect preserves the $\mathbb{Z}_2$ symmetry $\phi_3\to-\phi_3$. In our simulation, we place spins $\boldsymbol\Phi_{\mathbf x}\in\mathbb{R}^3$ on an $L\times L\times L_z$ periodic cubic lattice of transverse width $L_x=L_y\equiv L$ and longitudinal length $L_z$ along the defect worldline $z$, with Boltzmann weight $e^{-H}$. The bulk Hamiltonian reads
\begin{equation}
H_{\rm bulk}=-\beta\sum_{\langle\mathbf x\mathbf y\rangle}\boldsymbol\Phi_{\mathbf x}\cdot\boldsymbol\Phi_{\mathbf y}
+\sum_{\mathbf x}\big[\boldsymbol\Phi_{\mathbf x}^2+u(\boldsymbol\Phi_{\mathbf x}^2-1)^2\big],
\label{eq:lattice_model}
\end{equation}
where we fix $(u,\beta)=(5.2,0.68798521)$, such that the bulk is critical and its leading scaling correction is suppressed~\cite{Hasenbusch:2020gvi,ParisenToldin:2023}.

Adding an easy-axis anisotropy along $x=y=0$ gives
\begin{equation}
H_{\rm aniso}=H_{\rm bulk}+\frac{\tilde h}{4}\sum_{z}[\Phi_3(0,0,z)]^2,
\label{eq:H_aniso}
\end{equation}
which semiclassically favors $\boldsymbol\Phi\parallel\pm n$ for $\tilde h<0$. For the defect magnetization $M=L_z^{-1}\sum_z\Phi_3(0,0,z)$, the Binder cumulant~\cite{Binder:1981sa} $U=1-\langle M^4\rangle/(3\langle M^2\rangle^2)$ approaches $0$ in the disordered phase and $2/3$ in the ordered phase. With $L_z=8L$, the curves for $L=8$ to $128$ cross at $\tilde h_*=-9.3(1)$, as shown in \cref{fig:o3_mc}(a), and grow with $L$ towards $2/3$ for $\tilde h<\tilde h_*$. Extracting an effective dimension $\Delta_\phi^{\rm eff}$ from $\langle M^2\rangle\propto L^{-2\Delta_\phi^{\rm eff}}$ between sizes $L$ and $2L$ shows the same transition in \cref{fig:o3_mc}(b). For $\tilde h<\tilde h_*$, $\Delta_\phi^{\rm eff}$ approaches zero, as expected on $\D_+\oplus\D_-$, while for $\tilde h>\tilde h_*$ it increases with $L$ as the defect flows to $\D_0$. Evaluating $\Delta_\phi^{\rm eff}$ at the Binder crossing $\tilde h_*$, where the curves in \cref{fig:o3_mc}(b) also intersect, gives $0.113(5)$ for the order-parameter dimension on $\D_c$ in \cref{fig:phase}(b).

In \cref{eq:H_aniso}, the single coupling $\tilde h$ controls both the domain-wall density and the leading irrelevant perturbation on $\D_\pm$, which decays slowly as $L^{1-\Delta_{\rm line}}\propto L^{-0.6}$~\cite{Cuomo:2021kfm}. To separate these two scales within the ordered phase $\D_+\oplus\D_-$, we constrain the spins along the defect to two Ising states,
\begin{equation}
H_{\rm Ising}=H_{\rm bulk}\big|_{\boldsymbol\Phi(0,0,z)=A\sigma_z n}-K\sum_{z}\sigma_z\sigma_{z+1},
\label{eq:H_ising}
\end{equation}
where $\sigma_z=\pm1$, realizing the impurity spin of \cref{fig:phase}(b) on the lattice. Between spin flips, each uniform domain of $\sigma_z$ flows to $\D_+$ or $\D_-$ with bare pinning amplitude $A$. Tuning a uniformly pinned line without spin flips to $A_*\simeq1.0$ suppresses the leading $L^{1-\Delta_{\rm line}}$ correction, while increasing $K$ raises the bare spin-flip cost $2K$ and suppresses the bare domain-wall fugacity $y$ in \cref{eq:fugacity} toward the dilute-kink limit.

Treating $z$ as imaginary time, the two lowest transfer-matrix eigenstates on an $L\times L$ transverse slice in the ordered phase are even and odd under $n\to-n$, split by the tunneling gap $\delta E$. Flipping $\Phi_3$ and $\sigma_z$ across one constant-$z$ slice imposes $n\to-n$ antiperiodic boundary conditions along $z$ and defines the twisted partition function $Z_{\rm Ising}^{\rm tw}$. For $L_z\gg L$, excited cylinder states with gaps $\propto L^{-1}$~\cite{Cardy:1984rp,Cardy:1985yy} are exponentially suppressed in $L_z/L$, while kinks separated by distances $\gg L$ decouple. Relative to the periodic partition function $Z_{\rm Ising}$, the lowest doublet therefore gives
\begin{equation}
\frac{Z_{\rm Ising}^{\rm tw}}{Z_{\rm Ising}}=\tanh\!\left(\frac{L_z\,\delta E}{2}\right).
\label{eq:twist}
\end{equation}
Since $\delta E$ is the tunneling rate per unit $z$-length between $\D_+$ and $\D_-$ on an $L\times L$ slice, the running fugacity at transverse scale $L$ is $y_L=L\,\delta E$, so $\delta E\propto L^{-\Delta_W}$ up to $O(y_L^3)$ RG-flow corrections~\cite{Cardy:1984rp,Lanzetta:2025endpoint}. Using $L_z=8L$ amplifies the $\tanh$ argument $L_z\,\delta E=8y_L$ to $O(1)$, and \cref{fig:o3_mc}(c) shows in the dilute regime $K=0.6$ that $\delta E$ decays faster than $L^{-1}$ across $L=8$ to $192$. A joint RG-flow fit across $K=0$, $0.3$, and $0.6$ gives $\Delta_W=1.187(8)$, as detailed in \cref{app:mc} of the Supplemental Material. Independently, applying the same $\Phi_3\to-\Phi_3$ antiperiodic twist directly to \cref{eq:H_aniso} at $\tilde h=-20$, where the leading $L^{1-\Delta_{\rm line}}$ correction nearly vanishes, gives $\Delta_W=1.19(1)$ from a pure power-law fit up to $L=128$.

To determine $\Delta_E$, we freeze a segment of length $\ell$ along the defect,
\begin{equation}
H_\ell=H_{\rm bulk}\big|_{\boldsymbol\Phi(0,0,z)=A_*n,\;0\le z<\ell},
\label{eq:H_seg}
\end{equation}
with partition function $Z_\ell$. At $\ell=0$ the defect is absent, whereas at $\ell=L_z$ the pinned line closes around the full $z$ cycle without endpoints. For an open segment $0<\ell<L_z$, the pinned interval flows to $\D_+$ while the unpinned remainder flows to the trivial line $\D_0$, meeting at two defect endpoints $E$ and $\bar E$ as in \cref{fig:line}. At fixed $L_z/L$ and $\ell/L_z\in(0,1)$, conformal scaling gives $Z_\ell/Z_0\propto e^{-f\ell}L_z^{-2\Delta_E}$~\cite{Cardy:1985yy,Lanzetta:2025endpoint} with a nonuniversal line tension $f$, whereas the closed loop scales as $Z_{L_z}/Z_0\propto e^{-fL_z}$. The line tension therefore cancels in
\begin{equation}
R_E=\frac{Z_{L_z/4}}{Z_0}\,\frac{Z_{3L_z/4}}{Z_{L_z}}\propto L_z^{-4\Delta_E}.
\label{eq:RE}
\end{equation}
Choosing $L_z=L$, \cref{fig:o3_mc}(d) shows $R_E$ for $L=8$ to $128$, and power-law fits give $\Delta_E=0.157(5)$.

The resulting estimate $(\Delta_E,\Delta_W)=(0.157(5),1.187(8))$ lies within the bootstrap island of \cref{fig:stack}, above the fuzzy-sphere ranges. Update algorithms, partition-function estimators, systematic error budgets, and benchmark checks are detailed in \cref{app:mc} of the Supplemental Material.

\vspace{0.8em}
\noindent{\bf Discussion.} 
With the domain wall as an external operator, the endpoint bootstrap isolates the $O(3)$ pinning-field defect in the $(\Delta_E,\Delta_W)$ plane. Under assumptions that the fuzzy sphere supports, the island lies above $\Delta_W=1$. The domain wall is irrelevant, and an ordered easy-axis line in a critical Heisenberg magnet is stable, unlike its Ising counterpart. Fuzzy-sphere spectra give $\Delta_W=1.035$--$1.110$, and Monte Carlo simulations of a lattice easy-axis defect find the impurity order with $\Delta_W\simeq1.187$. An easy-axis impurity at a N\'eel transition should therefore carry a spontaneous moment while the bulk remains critical. Our analysis leaves open the interesting case of the $O(2)$ pinning-field defect, where it remains to be determined whether the domain wall is relevant or irrelevant.

This prediction could be tested with Rydberg atoms in optical tweezers. These arrays already realize two-dimensional Heisenberg antiferromagnets~\cite{Scholl:2021xxz}, prepare them close to their ground states~\cite{Chen:2022csb}, and control single atoms~\cite{Bornet:2024sjy,Qiao:2025dop}. The impurity would be one atom placed in a different pair of Rydberg levels. It cannot swap spin with its neighbors, so it couples to them only through the Ising term $\lambda\sigma\phi_3$, and a weak drive on that atom alone flips it with fugacity $y$. With the $SU(2)$-symmetric array tuned to its N\'eel transition by the spacing between pairs of atoms, the impurity should keep its orientation. Images of the array would then show the surrounding spins aligned with it, with alternating sign and a magnitude decaying as $r^{-\Delta_\phi}$, $\Delta_\phi\simeq0.519$. An easy-plane host, where domain walls proliferate, provides a control in which this alignment disappears.

The easy-axis impurity also belongs to a wider family. Spin impurities that preserve the bulk symmetry flow to nontrivial line defects in the critical $O(2)$ and $O(3)$ models~\cite{Cuomo:2022xgw,Komargodski:2025jbu,Sarma:2026lte}, with related flows for a spin in a Gaussian bath~\cite{Nahum:2022fqw,Weber:2022ada,Weber:2024uwg}. For the $SU(2)$-symmetric Bose--Kondo impurity, the endpoint bootstrap and fuzzy-sphere spectra confine the defect to closed islands for $S=1/2$ and $S=1$, as we will report separately.

More generally, the three methods play complementary roles. The bootstrap gives bounds once a few gaps are assumed, the fuzzy sphere tests these gaps and identifies the physical defect, and Monte Carlo checks the infrared phase on a lattice. This combination should apply to other strongly coupled defects in three dimensions, such as Wilson lines in critical gauge theories~\cite{Aharony:2022ntz,Maeda:2026tuw}, monodromy defects~\cite{Gimenez-Grau:2022czc,Tang:2026kzf}, and line defects at deconfined criticality~\cite{Liu:2026dlz}.

    \vspace{0.8em}

	\begin{acknowledgments}
	\noindent{\bf Acknowledgments.}
	    The authors would like to thank Zohar Komargodski, Ryan Lanzetta, Nayan Myerson-Jain, and David Poland for useful discussions. I.M., B.W., and W.L. are supported by the DOE Early Career Award DE-SC0025581, the Sloan Foundation, and the Simons Collaboration on Confinement and QCD Strings. The work of G.R. is supported by DOE grant DE-SC0017660. T.W. acknowledges support from the Harvard Quantum Initiative Fellowship and the Simons Collaboration on Ultra-Quantum Matter through Simons Foundation Grant No.~651440. The authors thank the Yale Center for Research Computing for computations run on the Bouchet cluster and the MIT Office of Research Computing and Data (ORCD) for providing computational resources. The authors used AI models, specifically Anthropic Claude Fable 5.2 and Opus 5.5 for developing the code and Google Gemini 4 Carbon for polishing the writing.
	\end{acknowledgments}

	\bibliography{refs}

    \widetext
	\begin{center}
		\textbf{\large Supplemental Material}
	\end{center}
	\appendix
	\setcounter{secnumdepth}{2}
\section{Bootstrap equations}
\label{app:bootstrap}

\noindent{\bf Correlators used in the bootstrap.} These orderings form 20 families under permutations, reflection, and $n\to-n$.
\begin{equation*}
\begin{aligned}
&\langle\phi\phi\phi\phi\rangle,\quad \langle ssss\rangle,\quad \langle QQQQ\rangle,\quad
 \langle\phi\phi ss\rangle,\quad \langle\phi\phi QQ\rangle,\quad
 \langle ssQQ\rangle,\quad \langle\phi\phi sQ\rangle,\\
&\langle\phi s\phi s\rangle,\quad \langle\phi Q\phi Q\rangle,\quad
 \langle sQsQ\rangle,\quad \langle\phi s\phi Q\rangle,\\
&\langle\phi\phi E\bar E\rangle,\quad \langle\phi sE\bar E\rangle,\quad
 \langle ssE\bar E\rangle,\quad \langle QQE\bar E\rangle,\quad
 \langle\phi QE\bar E\rangle,\quad \langle sQE\bar E\rangle,\quad
 \langle E\bar E E\bar E\rangle,\quad \langle E\bar E E_-\bar E_-\rangle,\\
&\langle W\bar W W\bar W\rangle,\quad \langle\bar E EW\bar W\rangle,\quad
 \langle EW\bar E_-\phi\rangle,\quad \langle EW\bar E_-s\rangle,\quad
 \langle EW\bar E_-Q\rangle.
\end{aligned}
\end{equation*}

\vspace{0.8em}

\noindent{\bf From correlators to crossing vectors.} All four insertions lie on the same straight line, with coordinates
$t_1<t_2<t_3<t_4$. Let $\Phi_i$ be an external primary of dimension
$\Delta_i$, with compatible junction labels.
Set $t_{ij}=|t_i-t_j|$, $\Delta_{ij}=\Delta_i-\Delta_j$, and
$\chi=t_{12}t_{34}/(t_{13}t_{24})$.
The reduced correlator is defined by
\begin{equation}
\begin{aligned}
&\langle\Phi_1(t_1)\Phi_2(t_2)\Phi_3(t_3)\Phi_4(t_4)\rangle =\frac{(t_{24}/t_{14})^{\Delta_{12}}
                 (t_{14}/t_{13})^{\Delta_{34}}}
                {t_{12}^{\Delta_1+\Delta_2}
                 t_{34}^{\Delta_3+\Delta_4}}\,
G_{1234}(\chi).
\end{aligned}
\label{eq:prl-reduced-correlator}
\end{equation}
For unit-normalized nonidentity exchanges, the $(12)(34)$ OPE gives
\begin{align}\label{eq:prl-block-expansion}
G_{1234}(\chi)
 =\langle\mathbf{1}\rangle^{-1}G_{\mathbf{1}}^{(s)}
  +\sum_{\mathcal O}C_{12,34}^{\mathcal O}
       f_{h_{\mathcal O},\chi}^{\Delta_{12},\Delta_{34}}, \qquad 
f_{h,\chi}^{a,b}
 =\chi^h\,{}_2F_1(h-a,h+b;\, 2h;\, \chi) \, .
\end{align}
Here $C_{12,34}^{\mathcal O}=c_{12\bar{\mathcal O}}c_{\mathcal O34}$
is a product of ordered three-point coefficients with conjugate junction labels. The channel $(12)\to\mathcal O\to(34)$ fixes a single intermediate Hilbert space. The identity normalization is $\langle\mathbf{1}\rangle=1$ for bulk exchange and $\langle\mathbf{1}\rangle=g$ for exchange in $\mathcal H^{++}$. For $\mathcal H^{+-}$ and $\mathcal H^{0+}$, $G_{\mathbf{1}}^{(s)}=0$, since these spaces contain no identity.

The $(23)(41)$ channel is obtained by the cyclic ordering $4123$. Comparing its kinematic prefactor with
\cref{eq:prl-reduced-correlator} gives
\begin{equation}
(1-\chi)^{\Delta_2+\Delta_3}G_{1234}(\chi)
=\chi^{\Delta_1+\Delta_2}G_{4123}(1-\chi).
\label{eq:prl-correlator-crossing}
\end{equation}
Inserting \cref{eq:prl-block-expansion} and its cyclic image expresses this equality as a sum of OPE bilinears multiplying known block combinations. The ordered three-point coefficients are related to the real OPE coordinates of \cref{tab:prl-ope-vectors} by reflection and $n\to-n$. Their fixed phases and signs are retained in the block matrices. Taking the nontrivial symmetric and antisymmetric combinations under $\chi\to1-\chi$ for the orderings listed above gives the 37 components.

For component $r$ and exchanged primary $\mathcal O$, collecting its OPE coefficients into $\boldsymbol\lambda_{\mathcal O}$ gives
\begin{equation}
\begin{aligned}
\sum_{i,j}\lambda_{i\mathcal O}
 (V_{r,\mathcal S})_{ij}\lambda_{j\mathcal O}
 &=\operatorname{Tr}\!\left(P_{\mathcal O}^{\mathcal S}
 V_{r,\mathcal S}\right), \qquad P_{\mathcal O}^{\mathcal S} =\boldsymbol\lambda_{\mathcal O}
   \boldsymbol\lambda_{\mathcal O}^{\mathsf T}.
\end{aligned}
\label{eq:prl-ope-bilinears}
\end{equation}
For $i\ne j$, a term $K\lambda_i\lambda_j$ assigns $K/2$ to each of the symmetric entries $V_{ij}$ and $V_{ji}$. Stacking $V_{r,\mathcal S}$ for $r=1,\ldots,37$ defines $\vec V_{\mathcal S}$. Extracting the bulk and line identities, with weights $1$ and $1/g$, yields \cref{eq:prl-bootstrap}.

% Source convention: Lanzetta, Liu and Metlitski, arXiv:2508.14964v2,
% Eqs. (2.17)--(2.21). The real-coordinate matrix organization agrees
% with scripts/on_q_system.py and scripts/on_external_wall_pmp.py.

\vspace{0.8em}

\noindent{\bf Full crossing equation and OPE vectors.} In \cref{eq:prl-bootstrap}, scalar sectors are understood as
one-dimensional matrices, $P=\lambda^2$. Resolving the nonidentity
exchanges by bulk parent rank, longitudinal parity, and junction
labels gives
\begin{align}  \label{eq:prl-bootstrap-expanded}
0={}&\vec V_{\mathbf{1}}^{00}
  +\frac{1}{g}\vec V_{\mathbf{1}}^{++} +\sum_{\mathcal O\in\mathcal B_0^+\setminus\{\mathbf1\}}
  \operatorname{Tr}\!\left(P_{\mathcal O}^{0,+}\vec V_{0,+}\right) + \sum_{\mathcal O\in\mathcal B_1^+}
  \operatorname{Tr}\!\left(P_{\mathcal O}^{1,+}\vec V_{1,+}\right)
 +\sum_{\mathcal O\in\mathcal B_1^-}
  \operatorname{Tr}\!\left(P_{\mathcal O}^{1,-}\vec V_{1,-}\right) \nonumber \\
&+\sum_{\mathcal O\in\mathcal B_2^+}
  \operatorname{Tr}\!\left(P_{\mathcal O}^{2,+}\vec V_{2,+}\right)
 +\sum_{\mathcal O\in\mathcal B_2^-}
  \lambda_{sQ\mathcal O}^{2}\vec V_{2,-} +\sum_{\mathcal O\in\mathcal B_3^+}
  \operatorname{Tr}\!\left(P_{\mathcal O}^{3,+}\vec V_{3,+}\right)
 +\sum_{\mathcal O\in\mathcal B_3^-}
  \lambda_{\phi Q\mathcal O}^{2}\vec V_{3,-} +\sum_{\mathcal O\in\mathcal B_4^+}
  \operatorname{Tr}\!\left(P_{\mathcal O}^{4,+}\vec V_{4,+}\right)
 \\
&+\sum_{j\geq5}\sum_{\mathcal O\in\mathcal B_j^+}
  \lambda_{E\bar E\mathcal O}^{2}\vec V_{j,+} +\sum_{\mathcal E\in\mathcal H^{0+}}
  \operatorname{Tr}\!\left(P_{\mathcal E}^{0+}\vec V^{0+}\right) +\sum_{\mathcal L\in\mathcal H^{++}\setminus\{\mathbf1\}}
  \operatorname{Tr}\!\left(P_{\mathcal L}^{++}\vec V^{++}\right)
 +\sum_{\mathcal W\in\mathcal H^{+-}}
  \lambda_{\bar EE_-\mathcal W}^{2}\vec V^{+-}. \nonumber
\end{align}
\Cref{tab:prl-ope-vectors} gives the real OPE vectors in
\cref{eq:prl-bootstrap-expanded}; the scalar sectors are written
explicitly in that equation. The endpoint coefficient
$\lambda_{EW\mathcal E}$ refers to $E\times W\to\mathcal E_-$,
after identifying $\mathcal E_-$ with its branch partner
$\mathcal E_+\in\mathcal H^{0+}$. It shares a matrix with the
coefficients for $A\times E\to\mathcal E_+$, with the relative
flip phases retained in $\vec V^{0+}$.
The bulk parent of rank $j$ has internal inversion parity $(-1)^j$,
as required for its retained $O(2)_n$-singlet component.

\begin{table}[htb]
\caption{OPE vectors in \cref{eq:prl-bootstrap-expanded}. Entries give
$\boldsymbol\lambda^{\mathsf T}$; each bulk row refers to a fixed
exchanged operator $\mathcal O$ of the stated rank and parity.}
\label{tab:prl-ope-vectors}
\centering
\renewcommand{\arraystretch}{1.25}
\setlength{\tabcolsep}{4pt}
\begin{tabular}{@{}ll@{}}
\toprule
Sector & OPE coefficients\\
\midrule
$\mathcal B_0^+$ &
$(\lambda_{E\bar E\mathcal O},\lambda_{\phi\phi\mathcal O},
\lambda_{ss\mathcal O},\lambda_{QQ\mathcal O})$\\
$\mathcal B_1^+$ &
$(\lambda_{E\bar E\mathcal O},\lambda_{\phi s\mathcal O},
\lambda_{\phi Q\mathcal O})$\\
$\mathcal B_1^-$ &
$(\lambda_{\phi s\mathcal O},\lambda_{\phi Q\mathcal O})$\\
$\mathcal B_2^+$ &
$(\lambda_{E\bar E\mathcal O},\lambda_{\phi\phi\mathcal O},
\lambda_{sQ\mathcal O},\lambda_{QQ\mathcal O})$\\
$\mathcal B_3^+$ &
$(\lambda_{E\bar E\mathcal O},\lambda_{\phi Q\mathcal O})$\\
$\mathcal B_4^+$ &
$(\lambda_{E\bar E\mathcal O},\lambda_{QQ\mathcal O})$\\
$\mathcal H^{0+}$ &
$(\lambda_{\phi E\mathcal E},\lambda_{sE\mathcal E},
\lambda_{QE\mathcal E},\lambda_{EW\mathcal E})$\\
$\mathcal H^{++}$ &
$(\lambda_{\bar EE\mathcal L},\lambda_{W\bar W\mathcal L})$\\
\bottomrule
\end{tabular}
\end{table}

The bulk identity has OPE vector $(1,1,1,1)^{\mathsf T}$ in the
$\mathcal B_0^+$ sector, while the line identity has vector
$g^{-1/2}(1,1)^{\mathsf T}$ in $\mathcal H^{++}$. Their contractions
define $\vec V_{\mathbf{1}}^{00}$ and
$\frac{1}{g}\vec V_{\mathbf{1}}^{++}$ in \cref{eq:prl-bootstrap-expanded}.
For the lowest endpoint, the vector is
$(a_\phi,a_s,a_Q,q)^{\mathsf T}$, where
$a_A=\lambda_{E\bar EA}$ and
$q=\lambda_{\bar EE_-W}$. The same $q$ occurs in the lowest wall
exchange; these coefficients are not varied independently between
channels. Bulk operators with $j\geq5$ couple only to $E\bar E$
among the chosen external pairs. Their crossing vectors depend on
the internal flip through $(-1)^j$.

\begin{figure*}[t!]
\centering
\includegraphics[width=\textwidth]{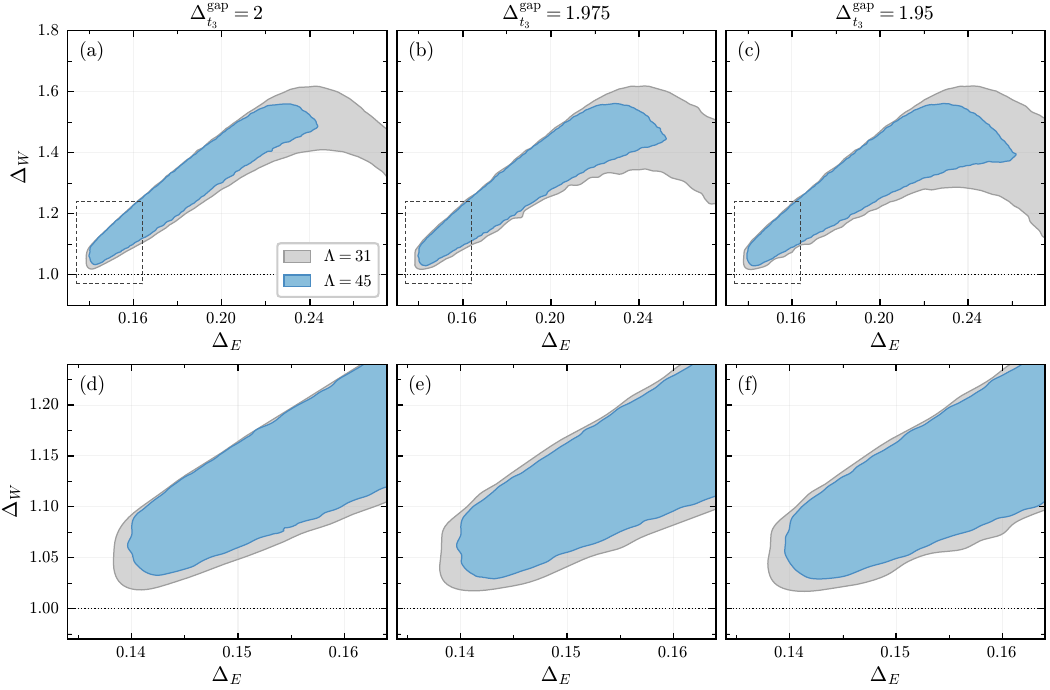}
\caption{Allowed regions under the assumptions of \cref{tab:assump}, with the threshold of the $n$-odd bulk spectrum seen by $E\bar E$ set to $\Delta^{\rm gap}_{t_3}=2$, $1.975$ and $1.95$ (left to right), at $\Lambda=31$ (gray) and $\Lambda=45$ (blue). Panels (a)--(c) show the whole island and panels (d)--(f) enlarge its left end, marked by the dashed boxes in (a)--(c). Each region is built as in \cref{fig:stack}, from the Delaunay triangulation of the points with a known status at that $\Lambda$. Every triangle with both allowed and excluded vertices is split along the segment joining the midpoints of its two edges between an allowed and an excluded vertex, and the boundary is then smoothed. The blue regions are those of \cref{fig:stack}. The dotted line is $\Delta_W=1$.}
\label{fig:slices}
\end{figure*}

\vspace{0.8em}
\noindent{\bf Numerical implementation.} 
For the crossing equation in \cref{eq:prl-bootstrap-expanded}, we keep the derivatives $\partial_\chi^m$ at $\chi=1/2$, odd $m$ for the
antisymmetric and even $m$ for the symmetric combination, with
$m\le\Lambda$. Two further rows fix $\lambda_{\phi\phi s}^2$ and
$\lambda_{\phi\phi T}^2=\Delta_\phi^2/(3C_T/C_T^{\rm free})$;
the other bulk OPE coefficients enter through fixed ratios to these two.
~\\

\noindent\textit{Positivity.} The exchanged operators are grouped into positive semidefinite matrices $P_{\mathcal O}$ in \cref{eq:prl-bootstrap}:
\begin{itemize}
\item the leading $8\times8$ matrix over $(\lambda_{E\bar E\phi},\lambda_{E\bar Es},\lambda_{E\bar EQ},\lambda_{\phi\phi s},\lambda^{(2)}_{E\bar E\phi},\lambda^{(2)}_{E\bar Es},\lambda^{(2)}_{E\bar EQ},\lambda_{EW\bar E_-})$, where the superscript $(2)$ denotes the level-two $SL(2,\mathbb R)$ primaries of the bulk scalars; the same matrix multiplies the exchange of $\phi,s,Q$ in the bulk channels, of $E$ in the endpoint channels, and of $W$ in the wall channel;
\item the stress tensor, a $2\times2$ matrix over $(\lambda_{E\bar ET},\lambda_{\phi\phi T})$ at $h=3$, with the couplings to $s$ and $Q$ fixed by the Ward identity;
\item $t_4$ as a $2\times2$ matrix over $(E\bar E,Q Q)$ for $2.95\le\Delta\le2.99056$;
\item continua: singlet $(E\bar E,\phi\phi,ss,QQ)$ and rank two $(E\bar E,\phi\phi,sQ,QQ)$ from $3$; $n$-odd $(E\bar E,\phi s,\phi Q)$ from $\Delta^{\rm gap}_{t_3}$; rank three $(E\bar E,\phi Q)$ from $3$; rank four $(E\bar E,QQ)$ from $3$; odd under the reflection of the line, from $2$; endpoints $(\phi E,sE,QE,EW)$ from {$1.65$}; line operators $(\bar EE,W\bar W)$ from {$1.40$}; domain walls $(\bar EE_-)$ from {$2.40$};
\item the line identity with weight $1/g=1+\delta$, $\delta\ge0$.
\end{itemize}
Only the $m=0$ components of the bulk $O(3)$ multiplets couple to the line, so the rank of an exchanged bulk operator is visible only through its parity $(-1)^j$ under $n\to-n$. This is why the rank-three and rank-four blocks are sub-blocks of the $n$-odd and singlet blocks.
~\\

\noindent\textit{Bulk input.} We use the central values of Ref.~\cite{Chester:2020iyt}: $\Delta_\phi=0.518936(67)$, $\Delta_s=1.59488(81)$, $\Delta_t=1.20954(32)$, $\lambda_{\phi\phi s}=0.524261(59)$, $\lambda_{sss}=0.5055(11)$, $\lambda_{tts}=0.98348(39)$, $\lambda_{\phi\phi t}=0.87451(22)$, $\lambda_{ttt}=1.49957(49)$, $C_T/C_T^{\rm free}=0.944524(28)$. At $\Lambda=31$ we repeated the points next to the bottom of the island with all inputs shifted by $+1\sigma$ and by $-1\sigma$; the bottom moves by at most $0.004$.
\vspace{0.8em}

\noindent{\bf Numerics.} We use SDPB~3.1.0~\cite{Simmons-Duffin:2015qma,Landry:2019qug} in feasibility mode, with radial order $64$, $92$ at $\Lambda=31$, $45$ and $768$ ($\Lambda=31$) or $1024$ ($\Lambda=45$) bits of precision. A point counts as allowed only if the primal objective is negative and the primal error is smaller than $10^{-50}$ times its modulus at $\Lambda=45$ and $10^{-40}$ times its modulus at $\Lambda=31$ and $39$; otherwise the run is continued without \texttt{--findPrimalFeasible}. A dual feasible solution, or a primal--dual optimal termination at zero objective, counts as an exclusion. The finite window of $t_4$ is sampled at Chebyshev nodes of the window with scalings that keep the constraint of order one over the whole window; with the default damped-rational sampling the upper part of a window is not constrained within the dual tolerance. We check exclusions independently by evaluating the saved functional on blocks computed directly from \cref{eq:prl-block-expansion}. Some functionals pass only after their components along the equations with external $W$, which are at the level of numerical noise, are set to zero.

Points are placed by Delaunay refinement in fixed boxes of the $(\Delta_E,\Delta_W)$ plane. If every assumption of a set $A$ is weaker than or equal to the corresponding assumption of $B$, and $A$ uses a subset of the equations of $B$, then a point excluded for $A$ at order $\Lambda$ is excluded for $B$ at every order $\ge\Lambda$, and a point allowed for $B$ at order $\Lambda$ is allowed for $A$ at every order $\le\Lambda$. In \cref{fig:slices} the triangulation of each panel uses, besides its own points, the points excluded with the same assumptions at lower $\Lambda$ and the points allowed under stronger assumptions at the same $\Lambda$.

\section{Fuzzy sphere methods}
\label{app:fuzzy}

\noindent\textbf{Hamiltonian and pinning fields.} We use the fuzzy-sphere regularization of the $O(3)$ model~\cite{Guo:2025odn}, with magnetic pinning defects~\cite{Yang:2026ON}. The lowest Landau level has $N_m=2s+1=R^2$ orbitals and four fermion flavors, an internal singlet $\psi_0$ and a vector $\psi_{a=1,2,3}$, filled with one fermion per orbital. With $\psi_\alpha(\Omega)=R^{-1}\sum_mY_{sm}(\Omega)c_{m\alpha}$ and $\int d\Omega\,|Y_{sm}|^2=1$, the density and the order parameter are $\rho=\sum_{\alpha=0}^3\psi_\alpha^\dagger\psi_\alpha$ and $V_a=\psi_a^\dagger\psi_0+\psi_0^\dagger\psi_a$, and the bulk Hamiltonian is
\begin{equation}
 H_{\rm bulk}=\int_{S_R^2}dA\left[\rho^2-U_1\sum_{a=1}^3V_a\nabla^2V_a\right]
 +h_1\sum_m c_{m0}^\dagger c_{m0},
 \label{eq:fs-hamiltonian}
\end{equation}
where $\nabla^2$ is the Laplacian on $S_R^2$ and the density products retain their one-body contractions. Tuning $h_1$ at each $U_1$ gives estimated critical points that differ only by irrelevant couplings, so comparing them helps separate finite-size corrections from the infrared data. We use
\begin{equation}
 (U_1,h_1)=(0.20,-0.0750),\ (0.23,-0.0851),\ (0.264,-0.0966),\ (0.30,-0.1087),\ (0.33,-0.1188).
 \label{eq:fs-trajectory}
\end{equation}
Writing $B_p=c_{p3}^\dagger c_{p0}+c_{p0}^\dagger c_{p3}$ for an orbital $p$, we add
\begin{equation}
 H_{\rm pin}=h_d(\sigma_NB_N+\sigma_SB_S) + h_2(\sigma_NB_{N'}+\sigma_SB_{S'}),\qquad \sigma_N,\sigma_S\in\{0,\pm1\}.
 \label{eq:fs-pinning}
\end{equation}
Here $N,S$ denote the pole orbitals and $N',S'$ their nearest neighbors in orbital index. Since a line through the origin pierces the sphere at the poles, the sectors $ab\equiv(\sigma_N,\sigma_S)=00,++,+-,+0$ realize $\D_0$, $\D_+$, the domain wall $W$ and the endpoint $E$. The reference data use $h_d=1000$ and $h_2=0$. In continuum normalization the pole coupling is $4\pi h_d$, since $V_3(N)=B_N/4\pi$. To vary the defect corrections independently of the bulk, the ED data also include $h_d=0.5,1,2$ at $U_1=0.264$, and $h_2=\pm0.01$ at $U_1=0.20,0.33$ and $h_2=-0.02,-0.01,0.01,0.02,0.04$ at $U_1=0.264$, with the other pinning parameter held at its reference value.

We use exact diagonalization (ED) for $N_m=6$--$12$ with FuzzifiED~\cite{Zhou:2025FuzzifiED}, building the Hamiltonian on GPUs and using Lanczos iteration (tolerance $10^{-10}$), and DMRG with block2~\cite{Zhai:2023block2} and bond dimensions up to $8000$ for $N_m=13$--$16$ at $U_1=0.20,0.264,0.33$. At $h_d=1000$ both methods restrict the pinned poles: ED fixes the total occupation of flavors $0,3$ summed over the pinned poles to the number of pins, and the DMRG spectral calculations freeze the lower pole eigenmode as occupied and the upper as empty, leaving the other flavors free. ED at smaller $h_d$ uses the unrestricted basis. Overlap calculations use a common fermion basis for all sectors and finite $h_d$. At $N_m=8,12$, the computed DMRG energy differences agree with ED to better than $10^{-5}$. We vary the bond dimension and initial state, and identify levels by symmetry and continuity in the parameters.

% [Nov 2026 edit] Original wording replaced by the red \added text above, kept for comparison:
% - "For each fixed particle number $N_m$ we choose units in which $R^2=N_m$."
% - "... we can define $\rho=\dots$ and $V_a=\dots$. Our Hamiltonian is"
% - "Following the idea of conformal perturbation theory we sample the estimated critical trajectory at"
% - "The sectors $00$, $++$, $+-$ and $+0$ correspond to the trivial defect, the pinning defect, a domain wall and an endpoint."
% - "Our couplings multiply orbital operators; since $V_3(N)=B_N/(4\pi)$, the coefficient of a continuum point insertion is $4\pi h_d$."
% - "We use exact diagonalization (ED) for $N_m=6$--$12$, with FuzzifiED and GPU Hamiltonian construction and Lanczos iteration (tolerance $10^{-10}$).
%    For $h_d=1000$, the ED basis fixes the total occupation of flavors $0,3$ summed over the pinned poles to the number of pins; smaller fields use the unrestricted basis.
%    For $N_m=13$--$16$ we use DMRG with block2 and bond dimensions up to $8000$, at $U_1=0.20,0.264,0.33$. The DMRG spectral calculations freeze the lower pole
%    eigenmode as occupied and the upper as empty, leaving the other flavors free. Overlap calculations use a common fermion basis and finite $h_d$."

\vspace{0.8em}
\noindent\textbf{Dimensions and overlaps.} Let $\mathcal E_i^{ab}$ denote the energy of level $i$ in sector $ab$. In radial quantization, energy differences are $\nu$ times dimension differences, with $\nu\simeq v/R$. We use either the bulk stress tensor or the defect displacement to fix this scale,
\begin{equation}
 \nu_T=\frac{\mathcal E_T^{00}-\mathcal E_0^{00}}{3},\qquad
 \nu_D=\frac{\mathcal E_{\hat D}^{++}-\mathcal E_0^{++}}{2},\qquad
 X_W=\frac{\mathcal E_0^{+-}-\mathcal E_0^{++}}{\nu},\qquad
 X_E=\frac{\mathcal E_0^{+0}-(\mathcal E_0^{++}+\mathcal E_0^{00})/2}{\nu}.
 \label{eq:fs-dimensions}
\end{equation}
The subtractions cancel local pole energies, and ordinary defect dimensions follow from $(\mathcal E_i^{++}-\mathcal E_0^{++})/\nu$. All fits use $\nu_D$, because the stress tensor is not resolved in the larger DMRG calculations. Levels are identified by their $O(2)_n$ charge $q$ and transverse spin. The tilt has $|q|=1$ and spin $0$, the displacement $q=0$ and spin $1$, scalar singlets $q=0$ and spin $0$, with reflections resolving the spectrum further. In the endpoint sector, $E'$ mixes with the nearly degenerate descendant $\partial^2E$. Their summed level is unaffected, so with $x_a,x_b$ measured in units of $\nu$ relative to $(\mathcal E_0^{++}+\mathcal E_0^{00})/2$ we use $X_{E'}=x_a+x_b-X_E-2$.

The energies do not determine the $g$-function of \cref{eq:g}. Through the $g$-theorem it decides whether the ordered impurity $\D_+\oplus\D_-$, whose $g$-function is $2g$, lies above $\D_0$, as drawn in \cref{fig:phase}(c). Following Ref.~\cite{Zhou:2023fqu}, we obtain $g$ from normalized ground-state overlaps between sectors,
\begin{equation}
 a=|\langle00|+0\rangle|,\quad b=|\langle++|+0\rangle|,\quad c=|\langle00|++\rangle|,
 \qquad g_{N_m}=(a/b)^2,\qquad X_E^{\rm ov}=-\frac12\log_2\frac{c}{ab}.
 \label{eq:fs-overlaps}
\end{equation}
Here $X_E^{\rm ov}$ estimates $\Delta_E$ independently of the energies. We retain DMRG overlaps only when their bulk ground-state energy is within $5\times10^{-5}$ of the lowest value obtained.

\vspace{0.8em}
\noindent\textbf{Conformal perturbation theory.} Finite-size spectra can be organized by perturbing the fixed-point Hamiltonian on the cylinder~\cite{Lao:2023zis,Lauchli:2025cpt}. After subtracting local identity contributions, its dimensionless form in each sector is
\begin{equation}
 \frac{R}{v}(H^{ab}-E_{\rm loc}^{ab})
 =D_*^{ab}+\sum_i u_i(R)\int_{S^2}d\Omega\,\mathcal B_i(\Omega)
 +\sum_{p,\alpha}\lambda_{\alpha p}(R)\widehat{\mathcal B}_{\alpha p},\qquad
 u_i=G_iR^{3-\Delta_i},\quad \lambda_{\alpha p}=\widehat G_{\alpha p}R^{1-{\hat\Delta_\alpha}}.
 \label{eq:fs-cpt-hamiltonian}
\end{equation}
The pole sum and bulk operators respect the microscopic symmetries. The bulk terms include a small relevant detuning from criticality, and all couplings must be perturbative at the sizes studied. The lowest defect singlet, $\Delta_{\rm line}\equiv\hat\Delta_1\simeq1.6$, gives corrections $\propto R^{1-\Delta_{\rm line}}\propto N_m^{-0.3}$, too slow for a polynomial extrapolation in $1/N_m$, so we eliminate the couplings instead.

A single defect perturbation would fix the relative shifts within each conformal tower: for the first descendant of a primary of dimension $\Delta$, the shift relative to the primary is $r_1=1+\Delta_{\rm line}(\Delta_{\rm line}-1)/(2\Delta)$. At $N_m=12$, the tilt tower instead gives $(X_{\partial\hat t}-2)/(X_{\hat t}-1)=2.13$--$3.44$ across $U_1$ in the stress-tensor normalization, against $r_1=1.52$ for $\Delta_{\rm line}=1.635$ before calibration corrections, and a common rescaling of each tower does not reconcile the values. We therefore retain several correction directions without assigning them to specific operators.

To first order, a target observable and the deviations of protected dimensions and descendant spacings are linear in the same couplings $\xi_i$: $X=X_{CFT}+\sum_iA_i\xi_i$ and $\delta P_j=\sum_iB_{ji}\xi_i$. The calibration preserves this structure, since normalizing an energy combination $Q_A=\Delta_A+\sum_ia_{Ai}\xi_i$ by a protected level $C$ gives $X_A=\Delta_CQ_A/Q_C=\Delta_A+\sum_i(a_{Ai}-a_{Ci}\Delta_A/\Delta_C)\xi_i$. If the retained deviations span the corrections affecting $X$, then $A_i=\sum_j\kappa_jB_{ji}$, which full column rank of $B$ guarantees, and eliminating the couplings gives \cref{eq:regression}. The $\kappa_j$ depend only on conformal data, whereas the couplings vary with $N_m$, $U_1$ and the pinning fields, so one set of $\kappa_j$ describes all configurations. Corrections outside the retained span remain as a systematic error, which we test with omitted protected quantities and different fitting ranges.

% [Nov 2026 edit] Removed from this paragraph; restore if wanted:
% - General descendant ratios: with $|A,k\rangle=P_\parallel^k|A\rangle/\sqrt{k!(2\Delta)_k}$, the generating function
%   $\langle A|e^{wK_\parallel}\widehat{\mathcal B}(1)e^{zP_\parallel}|A\rangle=C_{A\widehat{\mathcal B}A}/[(1-w)^h(1-z)^h(1-wz)^{2\Delta-h}]$ gives
%   $\delta e_{A,k}=\sum_{p,\alpha}\lambda_{\alpha p}C_{A\alpha p}\,r_k(h_\alpha,\Delta)$, $r_k(h,\Delta)=\frac{k!}{(2\Delta)_k}\sum_{c=0}^k[(h)_{k-c}/(k-c)!]^2(2\Delta-h)_c/c!$.
%   "Both poles give the same $r_k$, although their three-point coefficients may differ. Near degeneracies require diagonalizing the perturbation in the
%   nearly degenerate subspace. Integrated bulk perturbations involve bulk--defect--defect correlators, whose descendant ratios are not fixed by" that equation.
% - Displayed calibration equation (now inline) and the displayed regression $X=X^*+\sum_j\kappa_j\delta P_j+O(\xi^2)$ (now \cref{eq:regression} of the main text).
\vspace{0.8em}

\noindent\textbf{Fits and finite-size checks.} In the displacement normalization the two bulk deviations and five candidate defect deviations are
\begin{align*}
 \delta P_J=\frac{\mathcal E_J^{00}-\mathcal E_0^{00}}{\nu_D}-2,\;
 \delta P_\phi=\frac{\mathcal E_{\partial\phi}^{00}-\mathcal E_\phi^{00}}{\nu_D}-1,\;
 \delta P_{\hat t}=\frac{\mathcal E_{\hat t}^{++}-\mathcal E_0^{++}}{\nu_D}-1,\;
 \delta P_{W,k}=\frac{\mathcal E_{\partial^kW}^{+-}-\mathcal E_W^{+-}}{k\nu_D}-1,\;
 \delta P_E=\frac{\mathcal E_{\partial E}^{+0}-\mathcal E_E^{+0}}{\nu_D}-1,
 \label{eq:fs-protected-deviations}
\end{align*}
with $k=1,2,3$. The displacement deviation vanishes because it defines $\nu_D$. Each fit uses the two bulk deviations and three of the five defect deviations, giving ten models with six parameters, $X_{CFT}$ and five $\kappa_j$, fitted by unweighted least squares to all configurations with $N_m\ge N_{\min}$. For $N_{\min}=8,10,12$ the spectral fits contain $91$, $57$ and $26$ points, including the twelve DMRG configurations. Fits to $g$ use only configurations with accepted overlaps.

The two omitted defect deviations test each model. Fitted as targets on the same configurations, their extrapolated values should vanish. We rank the models by the larger of the two, keep the five best at each $N_{\min}$, and quote the range of $X_{CFT}$ over these fifteen fits. Including the pinning-field variations reduces the largest omitted-deviation value in ED from up to $0.08$ to $0.005$--$0.015$.

\begin{figure*}[t]
\centering
\includegraphics[width=\textwidth]{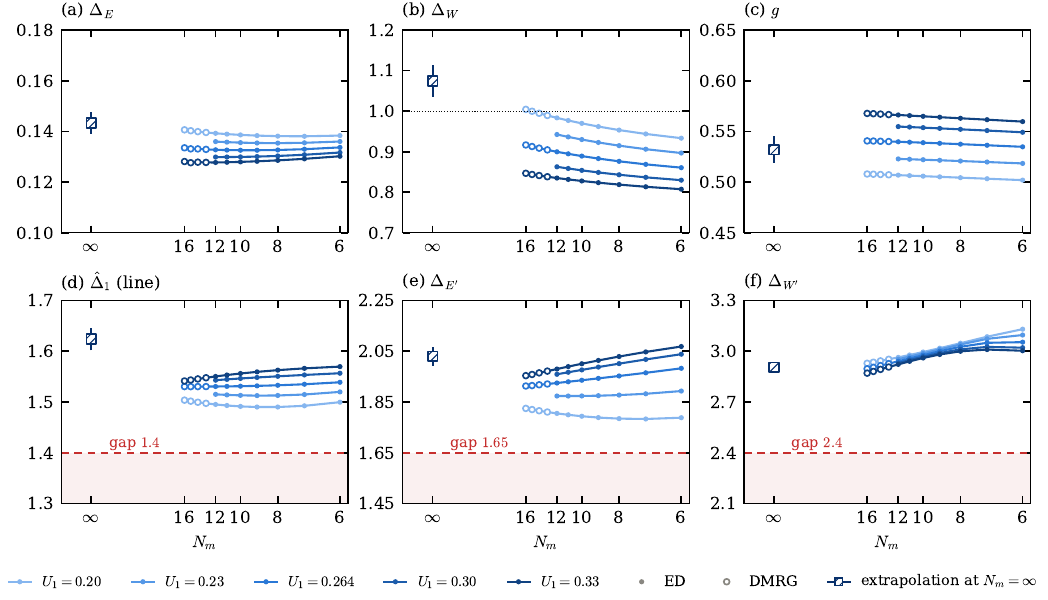}
\caption{Spectra and overlap estimates along \cref{eq:fs-trajectory}. Filled and open symbols denote ED and DMRG in the stress-tensor normalization. DMRG levels are converted with $\nu_D/\nu_T$ extrapolated from ED, which does not enter the fits. Bars at $N_m=\infty$ span the retained fits over $N_{\min}=8,10,12$. Panel (d) plots $\hat\Delta_1\equiv\Delta_{\rm line}$, and panel (e) uses the $E',\partial^2E$ trace estimator. Dashed lines in (d)--(f) mark the thresholds $1.4$, $1.65$ and $2.4$.}
\label{fig:fuzzy}
\end{figure*}

\begin{table}[t]
\caption{Fuzzy-sphere estimates from the fits described in the text. The ranges measure the spread among retained fits, not statistical confidence intervals or rigorous bounds. The ED column uses fits in the stress-tensor normalization, where the displacement is an additional candidate deviation.}
\label{tab:fuzzy}
\begin{ruledtabular}
\begin{tabular}{lll}
Observable & ED, $N_m\le12$ & ED and DMRG, $N_m\le16$\\\hline
$\Delta_E$ (energies) & $0.131$--$0.141$ & $0.139$--$0.148$\\
$\Delta_E$ (overlaps) & $0.133$--$0.143$ & ---\\
$\Delta_W$ & $1.02$--$1.07$ & $1.035$--$1.110$\\
$\Delta_{\rm line}$, lowest singlet on $\D_+$ & $1.60$--$1.66$ & $1.60$--$1.65$\\
$\Delta_{E'}$ & $1.91$--$2.05$ & $1.99$--$2.07$\\
$\Delta_{W'}$ & $2.87$--$2.98$ & $2.88$--$2.93$\\
$g$ & $0.54$--$0.58$ & $0.52$--$0.55$
\end{tabular}
\end{ruledtabular}
\end{table}

Residual drift remains visible when the larger sizes are included. As $N_{\min}$ increases from $8$ to $12$, the retained ranges move from $1.035$--$1.10$ to $1.09$--$1.11$ for $\Delta_W$, from $0.139$--$0.146$ to $0.146$--$0.148$ for $\Delta_E$, and from $0.526$--$0.545$ to $0.519$--$0.524$ for $g$. The drift raises $\Delta_W$, away from the marginal value $1$. These ranges include the observed drift, but further corrections remain possible. The defect dimensions exceed the gaps assumed in \cref{tab:assump} by at least $0.2$, and the overlap estimate of $\Delta_E$ agrees with the energy estimate. The spectra thus support the bootstrap gap assumptions and favor an irrelevant domain wall.

\section{Monte Carlo methods}
\label{app:mc}

\noindent\textbf{Lattice ensembles and cluster updates.} We simulate the bulk-improved $\phi^4$ Hamiltonian $H_{\rm bulk}$ in \cref{eq:lattice_model}, generalized to $N$-component spins $\boldsymbol\Phi_{\mathbf x}\in\mathbb{R}^N$ with single-site potential $V(\boldsymbol\Phi)=\boldsymbol\Phi^2+u(\boldsymbol\Phi^2-1)^2$ on a periodic lattice of transverse width $L_x=L_y\equiv L$ and worldline length $L_z$. Fixing $(u,\beta)=(5.2,0.68798521)$ for $O(3)$ and $(1.1,0.3750966)$ for the $O(1)$ Ising benchmark places the bulk at criticality while tuning away its leading bulk scaling correction~\cite{Hasenbusch:1999cc,Hasenbusch:2020gvi,ParisenToldin:2023}. With the defect axis $n=e_N$ along the $N$th component, $\Phi_N$ denotes $\Phi_3$ for $O(3)$ and $\Phi_1$ for $O(1)$. Along $x=y=0$, we simulate $H_{\rm aniso}$, $H_{\rm Ising}$, and $H_\ell$ in \cref{eq:H_aniso,eq:H_ising,eq:H_seg}. In $H_{\rm Ising}$, constraining $\boldsymbol\Phi(0,0,z)=A\sigma_z n$ drops the constant potential $V(An)$ and combines the bulk bond $-\beta A^2\sigma_z\sigma_{z+1}$ with $-K\sigma_z\sigma_{z+1}$ into total Ising coupling $\beta A^2+K$, allowing $A$ and $K$ to tune defect-singlet corrections and bare domain-wall density independently.

Each Monte Carlo sweep combines local updates with nonlocal cluster reflections. On $H_{\rm aniso}$ and $H_{\rm Ising}$, we apply one single-site Metropolis box sweep tuned during equilibration to $\simeq50\%$ acceptance and two overrelaxation sweeps~\cite{Creutz:1987xi} reflecting each spin across the sum of its six neighbors. Because this reflection preserves $|\boldsymbol\Phi_{\mathbf x}|^2$ and bulk bond energies, it is accepted with probability $1$ on all bulk sites, whereas on the defect line of $H_{\rm aniso}$ it changes the anisotropy energy by $\delta H=(\tilde h/4)[(\Phi'_N)^2-\Phi_N^2]$ and is accepted with Metropolis probability $\min(1,e^{-\delta H})$. Constrained sites of $H_{\rm Ising}$ and frozen sites of $H_\ell$ are not reflected, and on $H_{\rm Ising}$ each defect spin $\sigma_z=\pm1$ is updated instead by a heat-bath step. We then perform one Swendsen--Wang cluster reflection~\cite{Swendsen:1987ce} of $\Phi_N\to-\Phi_N$, simultaneously flipping $\sigma_z\to-\sigma_z$ on $H_{\rm Ising}$, activating nearest-neighbor bonds with probability
\begin{equation}
p_{\mathbf x\mathbf y}=\max\!\big\{0,\,1-\exp(-2J_{\mathbf x\mathbf y}\Phi_{N,\mathbf x}\Phi_{N,\mathbf y})\big\},\qquad
J_{\mathbf x\mathbf y}=\begin{cases}
\beta+K/A^2, & \text{along the Ising defect line},\\
\beta, & \text{otherwise},
\end{cases}
\label{eq:sm-sw}
\end{equation}
where $\Phi_N=A\sigma_z$ on the Ising line reproduces the bond weight $(\beta A^2+K)\sigma_z\sigma_{z+1}$, and flipping each cluster with probability $1/2$. On frozen segments $H_\ell$, each sweep applies the local updates followed by two Swendsen--Wang reflections of $\boldsymbol\Phi_{\mathbf x}\cdot\hat{\mathbf u}$ along random unit axes $\hat{\mathbf u}$ at $J_{\mathbf x\mathbf y}=\beta$, holding fixed any cluster touching a frozen site.

Every parameter point $(L,K,\tilde h)$ and every segment length $\ell$ uses independent random seeds so that multi-size and telescopic fits are statistically uncorrelated. At $L_z=8L$, we sample $8$ to $16$ chains of $8\times10^4$ to $1.7\times10^5$ sweeps per point for $O(3)$ $H_{\rm Ising}$ at $A=1.0$ and $K\in\{0,0.3,0.6\}$ over $L=8$ to $128$, $16$ chains of $3.6\times10^4$ sweeps at $L=192$, and comparable statistics across $22$ couplings $\tilde h\in[-24,-2.6]$ for $H_{\rm aniso}$ up to $L=128$. For $H_\ell$ at $L_z=L\le128$, each required $\ell$ runs for $2\times10^5$ sweeps. Uncertainties are computed by jackknife blocking over $2\times10^3$ to $5\times10^3$ sweeps, far exceeding autocorrelation times of $\lesssim130$ sweeps. For the twisted splitting on $H_{\rm Ising}$ and $H_{\rm aniso}$, each point takes the larger of this blocked error and the chain-level jackknife error across independent Markov chains to capture slow inter-chain fluctuations at large $L$.

\vspace{0.8em}
\noindent\textbf{Ordering transition and improved pinning amplitude.} On $H_{\rm aniso}$ at $L_z=8L$, we extract $\tilde h_*$ and the critical defect dimension $\Delta_\phi$ from $M=L_z^{-1}\sum_z\Phi_N(0,0,z)$ via the Binder cumulant $U=1-\langle M^4\rangle_L/(3\langle M^2\rangle_L^2)$~\cite{Binder:1981sa} and two-size effective dimension $\Delta_\phi^{\rm eff}$ defined by $\langle M^2\rangle_L/\langle M^2\rangle_{2L}=2^{2\Delta_\phi^{\rm eff}}$. Fitting $U$ and $\ln\langle M^2\rangle_L$ to weighted cubic polynomials in $\tilde h$ across windows bracketing the transition, or quadratic polynomials at $L=96$ and $128$, we solve $U(\tilde h_*(L),L)=U(\tilde h_*(L),2L)$ for $L\in\{8,12,16,24,32,48,64\}$ and evaluate $\Delta_\phi^{\rm eff}$ at $\tilde h_*(L)$ with $400$ bootstrap resamplings. Evaluating $\Delta_\phi^{\rm eff}$ at two-size Binder crossings avoids the larger noise of crossing $\Delta_\phi^{\rm eff}$ curves across three sizes $(L,2L,4L)$. Weighted averages over $L\ge L_{\min}$, rescaling fit errors by $\sqrt{\chi^2/{\rm dof}}$ when $\chi^2/{\rm dof}>1$, span $-9.39(8)$ to $-9.29(8)$ and $0.1115(38)$ to $0.1140(40)$ across $L_{\min}\in\{16,24\}$ and windows $[-11,-7]$ and $[-10.5,-7.5]$, giving $\tilde h_*=-9.3(1)$ and $\Delta_\phi^{\rm eff}=0.113(5)$ in \cref{tab:mc-summary}.

Before measuring $\Delta_W$ and $\Delta_E$ on $H_{\rm Ising}$ and $H_\ell$, we choose the pinned spin length $A$ to suppress leading defect scaling corrections. Any $A>0$ flows to $\D_+$, where the lowest $O(N-1)$-singlet defect operator above the identity has dimension $\Delta_{\rm line}\simeq1.6$~\cite{Cuomo:2021kfm,Yang:2026ON} and produces a slow irrelevant correction $\propto\zeta(A)\,L^{1-\Delta_{\rm line}}$. Because the bare amplitude $\zeta(A)$ changes sign with $A$, we locate the root $\zeta(A_*)=0$ on closed uniform frozen lines with $\ell=L_z=L$ on $L^3$ cubes, free of domain walls and endpoints. A $\D_+$ line polarizes the bulk as $\langle\Phi_N(\mathbf x)\rangle\propto|\mathbf x_\perp|^{-\Delta_\phi}$, so the spatially averaged bulk spin $\mathbf m=L^{-3}\sum_{\mathbf x}\boldsymbol\Phi_{\mathbf x}$ scales as $\langle m_N\rangle\propto L^{-\Delta_\phi}$. Using $\Delta_\phi=0.51894$ in $O(3)$, the dimensionless combinations $Y_1=L^{\Delta_\phi}\langle m_N\rangle$, $Y_2=\langle m_N^2\rangle/\langle m_N\rangle^2$, and $Y_3=\langle |\mathbf m_\perp|^2\rangle/\langle m_N\rangle^2$ approach $L$-independent constants $Y_i^*$ at $\zeta(A_*)=0$, and expand away from $A_*$ as
\begin{equation}
Y_i(A,L)=Y_i^*+c_i\,\zeta(A)\,L^{1-\Delta_{\rm line}}+d_i\,\big[\zeta(A)\,L^{1-\Delta_{\rm line}}\big]^2\qquad (i=1,2,3),
\label{eq:sm-global}
\end{equation}
with $c_1=1$. Fitting $Y_{1,2,3}$ jointly across $A\in\{0.75,1.0,1.25,1.5,2.0\}$ and $L=12$ to $128$ yields $\Delta_{\rm line}=1.551(4)$ and $\zeta(A)=-0.38$, $-0.015$, $0.19$, $0.33$, and $0.51$, crossing zero at $A_*=1.02$ with $\chi^2/{\rm dof}=1.7$ for $L\ge24$. Because $\zeta(1.0)=-0.015$ is already twentyfold smaller than generic $O(1)$ values, $H_{\rm Ising}$ uses $A=1.0$ with this residual included in \cref{tab:mc-dw}, whereas $H_\ell$ uses $A_*=1.02$. Fitting $Y_{1,2}$ for $O(1)$ across $L=8$ to $64$ gives $\Delta_{\rm line}=1.618(9)$ and $A_*=1.24$.

\vspace{0.8em}
\noindent\textbf{Domain-wall dimension and joint RG fit.} Let $\mathcal T$ denote the transfer matrix advancing an $L\times L$ slice along $z$ in $H_{\rm Ising}$, and $\mathcal R$ the reflection $\Phi_N\to-\Phi_N$, $\sigma_z\to-\sigma_z$. In the ordered phase, the lowest $\mathcal R$-even and $\mathcal R$-odd eigenstates are split by $\delta E(L)$ below cylinder excitations of gap $\Delta E_{\rm exc}\propto L^{-1}$~\cite{Cardy:1984rp,Cardy:1985yy}. Antiperiodic boundary conditions across one $z$ slice insert $\mathcal R$ into the trace,
\begin{equation}
\frac{Z_{\rm Ising}^{\rm tw}}{Z_{\rm Ising}}=\frac{\operatorname{Tr}(\mathcal R\mathcal T^{L_z})}{\operatorname{Tr}(\mathcal T^{L_z})}
=\tanh\!\left(\frac{L_z\,\delta E(L)}{2}\right)+O\!\big(e^{-L_z\Delta E_{\rm exc}}\big)=P_{\rm even}.
\label{eq:sm-trace}
\end{equation}
Here $P_{\rm even}$ is the fraction of periodic Swendsen--Wang configurations in \cref{eq:sm-sw} without odd-$z$-winding clusters: activated bonds lock cluster spins parallel, so odd-winding clusters admit zero spin assignments under the antiperiodic twist, whereas all other bond configurations have equal weight in $Z_{\rm Ising}^{\rm tw}$ and $Z_{\rm Ising}$. Inverting \cref{eq:sm-trace} at $L_z=8L$ gives $\delta E(L)=(2/L_z)\operatorname{artanh}P_{\rm even}$. As an independent check without twisted boundary conditions, effective two-state dynamics $H_{\rm eff}=-\frac{1}{2}\delta E\,\sigma^x$ along imaginary time $z$ gives the defect structure factor $S_m=L_z^{-1}\big|\sum_z e^{i\omega_m z}\Phi_N(0,0,z)\big|^2$ at Matsubara frequency $\omega_m=2\pi m/L_z$ a Lorentzian form $\propto(\cosh\delta E-\cos\omega_m)^{-1}+c_{\rm bg}$. This yields three untwisted correlation estimators for $\delta E$,
\begin{equation}
\frac{\langle M^4\rangle}{\langle M^2\rangle^2}=\frac{3(x-\tanh x)}{x\tanh^2 x},\quad
\frac{S_0}{S_1}=\frac{\cosh\delta E-\cos\omega_1}{\cosh\delta E-1},\quad
\frac{S_0-S_1}{S_1-S_2}=\frac{1-\cos\omega_1}{\cos\omega_1-\cos\omega_2}\,\frac{\cosh\delta E-\cos\omega_2}{\cosh\delta E-1},
\label{eq:sm-checks}
\end{equation}
where $x=L_z\,\delta E/2$, $\omega_1=2\pi/L_z$, and $\omega_2=4\pi/L_z$. Here $S_0/S_1$ sets $c_{\rm bg}=0$, whereas $(S_0-S_1)/(S_1-S_2)$ cancels the short-distance background $c_{\rm bg}$ to test against excited-state contamination in \cref{eq:sm-trace}.

To combine different couplings $K$, we form the running fugacity $y_L\equiv L\,\delta E(L)$. Around $\D_+\oplus\D_-$, invariance under $y_L\to-y_L$ forbids an $O(y_L)$ term in \cref{eq:fugacity}, giving
\begin{equation}
\frac{d\ln y_L}{d\ln L}=(1-\Delta_W)+B\,y_L^2+O(y_L^4)
\quad\Longrightarrow\quad
y_L(K)=\frac{y_K\,(L/L_0)^{1-\Delta_W}}{\sqrt{\,1-\dfrac{B\,y_K^2}{\Delta_W-1}\Big[1-(L/L_0)^{2(1-\Delta_W)}\Big]\,}},
\label{eq:sm-flow}
\end{equation}
integrated from $L_0=32$ with $y_K\equiv y_{L_0}(K)$. Both $\Delta_W$ and $B$ are universal properties of $\D_+\oplus\D_-$, while increasing $K$ raises the bare spin-flip cost $2K$ and changes only the starting value $y_K$ on this universal curve. Thus $K=0.6$ starts in the dilute regime $y_K\ll1$ and follows $\delta E\propto L^{-\Delta_W}$ directly, whereas $K=0$ and $0.3$ show $B y_K^2$ curvature at small $L$ before approaching the same asymptotic slope. Keeping points with $0.03<P_{\rm even}<0.97$ and relative $\delta E$ error below $2.5\%$, we fit $\ln y_L(L,K)$ simultaneously across $K\in\{0,0.3,0.6\}$ over $L=24$ to $192$ with five parameters: two shared universal parameters $(\Delta_W,B)$ and three initial amplitudes $(y_{K=0},y_{K=0.3},y_{K=0.6})$, obtaining $\Delta_W=1.1866(33)$ and $B\simeq1.6$ at $\chi^2/{\rm dof}=20.1/16$. Because $H_{\rm Ising}$ was simulated at $A=1.0$ slightly below $A_*=1.02$, any residual leading irrelevant perturbation on $\D_\pm$ from \cref{eq:sm-global} modifies \cref{eq:sm-flow} to
\begin{equation}
y_L^{\rm corr}(K)=\big(1+b_K\,L^{1-\Delta_{\rm line}}\big)\,y_L(K),
\label{eq:sm-drift}
\end{equation}
where auxiliary runs at $A=0.85$ and $1.15$ bound $|b_K|\le0.04$ at $A=1.0$.

\begin{table}[t]
\caption{Systematic checks on the $O(3)$ domain-wall dimension $\Delta_W$ ($K\in\{0,0.3,0.6\}$, $L=24$ to $192$, $L_z=8L$). All variations keep $L_{\min}=24$ unless noted. The last two rows are cross-checks not included in $\sigma_{\rm sys}$.}
\label{tab:mc-dw}
\begin{ruledtabular}
\begin{tabular}{lcc}
Fit / systematic variation & Fitted $\Delta_W$ & Assigned shift $|\delta\Delta_W|$\\ \hline
Reference joint RG fit, \cref{eq:sm-trace,eq:sm-flow} & $1.1866(33)$ & $0$\\
Minimum size cutoff, \cref{eq:sm-flow} ($L_{\min}=16,32$) & $1.1832$, $1.1875$ & $0.0034$\\
Maximum size cutoff, \cref{eq:sm-flow} ($L_{\max}=128$) & $1.1838$ & $0.0028$\\
Residual $L^{1-\Delta_{\rm line}}$, \cref{eq:sm-drift} ($b_K=-0.04,+0.04$) & $1.1890$, $1.1842$ & $0.0024$\\
Cubic RG coefficient, \cref{eq:sm-flow} ($B=0.91,1.69$) & $1.1772$, $1.1861$ & $0.0045$\\
Omitting one coupling, \cref{eq:sm-flow} ($K=0$, $0.3$, or $0.6$) & $1.1867$--$1.1870$ & $0.0004$\\
Untwisted correlators, \cref{eq:sm-checks} ($\tfrac{\langle M^4\rangle}{\langle M^2\rangle^2},\,\tfrac{S_0}{S_1},\,\tfrac{S_0-S_1}{S_1-S_2}$) & $1.1820(44)$, $1.1833(46)$, $1.1864(52)$ & $0.0027$\\ \hline
Power-law fit, \cref{eq:sm-flow} ($B=0$, $K=0.6$, $L_{\min}=24$) & $1.1832(38)$ & ---\\
Free prefactor $b_K$ per $K$, \cref{eq:sm-drift} ($L_{\min}=16$) & $1.204$--$1.210$ & ---
\end{tabular}
\end{ruledtabular}
\end{table}

\Cref{tab:mc-dw} summarizes six systematic checks: varying $L_{\min}$ and $L_{\max}$, including the residual factor in \cref{eq:sm-drift} at $b_K=\pm0.04$ with $\Delta_{\rm line}=1.56$, holding $B$ within $\pm30\%$ of $1.30$, dropping each $K$, and refitting $\delta E$ from the untwisted correlators in \cref{eq:sm-checks} compared against the blocked-error reference $1.1847(30)$. Further truncating $L_{\max}$ to $96$ gives $1.1801(45)$. Combining the six assigned shifts in quadrature gives $\sigma_{\rm sys}=0.007$ and $\Delta_W=1.187(8)$, while pure power-law fits at $K=0.6$ as $L_{\min}$ increases and unconstrained $b_K$ fits spanning $1.204$ to $1.210$ both favor $\Delta_W\ge1.187$.

Repeating the same $\Phi_3\to-\Phi_3$ twisted measurement of \cref{eq:sm-trace} on $H_{\rm aniso}$ at $L_z=8L$, the $L^3$ calibration of \cref{eq:sm-global} places $\tilde h=-20$ near the improved point with $\zeta\simeq+0.02$. At $\tilde h=-20$, a pure power-law fit $\delta E\propto L^{-\Delta_W}$ up to $L=128$ gives $\Delta_W=1.187(2)$, $1.186(3)$, $1.186(4)$, and $1.193(5)$ for $L_{\min}=12$, $16$, $24$, and $32$, with $\chi^2/{\rm dof}=4.5/5$ at $L_{\min}=16$, yielding $\Delta_W=1.19(1)$ in \cref{tab:mc-summary}. Including seven unimproved couplings across $\tilde h\in[-24,-14]$ in a joint fit to \cref{eq:sm-drift} with a free amplitude $b_{\tilde h}$ per $\tilde h$ at $\Delta_{\rm line}=1.57$ and $B=1.3$ gives a consistent range $1.180(6)$ to $1.209(15)$ for $L_{\min}\in\{12,16,24\}$.

\vspace{0.8em}
\noindent\textbf{Endpoint dimension and Ising benchmark.} Because direct reweighting between $Z_0$ and a macroscopic segment $Z_\ell$ fails exponentially with $\ell$, we factorize $Z_\ell/Z_0=\prod_{m=0}^{\ell-1}r_m$ in $H_\ell$ at $L_z=L$ and $A=A_*$ into single-site step ratios $r_\ell\equiv Z_{\ell+1}/Z_\ell$~\cite{deForcrand:2000fi}. Integrating out the unconstrained spin at $\mathbf x_\ell=(0,0,\ell)$ in the molecular field $\mathbf F_{\mathbf x_\ell}$ equal to the sum of its six neighbors gives
\begin{equation}
r_\ell=\left\langle\frac{\exp[\beta A_* n\cdot\mathbf F_{\mathbf x_\ell}-V(A_*n)]}{z_1(|\mathbf F_{\mathbf x_\ell}|)}\right\rangle_{H_\ell},\quad
z_1(F)=\int d^3\boldsymbol\Phi\,e^{\beta\boldsymbol\Phi\cdot\mathbf F-V(\boldsymbol\Phi)}
=4\pi\int_0^\infty d\Phi\,\Phi^2\frac{\sinh(\beta F\Phi)}{\beta F\Phi}e^{-V(\Phi)},
\label{eq:sm-rell}
\end{equation}
with $z_1(F)$ tabulated by Simpson quadrature. We average over both symmetric segment ends $(0,0,\ell)$ and $(0,0,L_z-1)$ and over $128$ local sweeps inside two $7^3$ cubes around them after each lattice sweep. For $x=\ell/L_z\in(0,1/2)$, the double ratio
\begin{equation}
\ln R_E^{(x)}=\ln\frac{Z_{xL_z}}{Z_0}+\ln\frac{Z_{(1-x)L_z}}{Z_{L_z}}
=\sum_{\ell=0}^{xL_z-1}\ln r_\ell-\sum_{\ell=(1-x)L_z}^{L_z-1}\ln r_\ell
\label{eq:sm-REx}
\end{equation}
reproduces \cref{eq:RE} at $x=1/4$, cancels the line tension $f$ and $O(L^{-1})$ Casimir energy difference~\cite{Cardy:1985yy,Lanzetta:2025endpoint}, and sums step variances across independent chains. Fitting $\ln R_E^{(x)}(L)=-4\Delta_E\ln L+c_0+a\,L^{-p}$ across $32$ models spanning $x\in\{1/4,1/8\}$, $L_{\min}\in\{12,16,24,32\}$, and $a=0$ or $p\in\{\Delta_{\rm line}-1,1,2\}$ leaves $26$ accepted fits with ${\rm dof}\ge2$ and rescaled error below $0.006$, giving median $\Delta_E=0.1569$, $\sigma_{\rm stat}=0.0018$, $16$th-to-$84$th percentile spread $\sigma_{\rm sys}={}^{+0.0047}_{-0.0028}$, and $\Delta_E=0.157(5)$.

To benchmark on the 3D Ising model $O(1)$, where $\Delta_W<1$ makes domain walls relevant~\cite{Lanzetta:2025endpoint}, we replace $\boldsymbol\Phi_{\mathbf x}\in\mathbb{R}^3$ with scalar spins $\Phi_{\mathbf x}\in\mathbb{R}$ at $(u,\beta)=(1.1,0.3750966)$~\cite{Hasenbusch:1999cc}, obtaining $\Delta_{\rm line}=1.618(9)$ and $A_*=1.24$ from $Y_{1,2}$ in \cref{eq:sm-global} across $L=8$ to $64$. We then simulate $H_{\rm Ising}$ at $L_z=8L$ across $L=8$ to $64$, $A\in\{0.9,1.1,1.3,1.5\}$, and $K\in\{0.6,1.0,1.4\}$ with $8$ chains of up to $10^5$ sweeps. Joint fits to \cref{eq:sm-flow} for $L\ge24$ bracketing $A_*=1.24$ give $\Delta_W=0.808(5)$ at $A=1.1$ and $0.833(5)$ at $A=1.3$, and a pure power law at dilute $K=1.4$ gives $0.824(4)$, yielding $\Delta_W=0.82(1)$. Segment ratios at $A_*=1.24$ and $L_z=L\le128$ across $28$ accepted fits give $0.1073(17)$ with systematic spread $\pm0.0018$, yielding $\Delta_E=0.107(3)$, both matching Ref.~\cite{Lanzetta:2025endpoint}. \Cref{tab:mc-summary} summarizes all estimates.

\begin{table}[t]
\caption{Summary of Monte Carlo estimates for the critical $O(3)$ model and $O(1)$ Ising benchmark. Quoted uncertainties combine statistical and systematic errors.}
\label{tab:mc-summary}
\begin{ruledtabular}
\begin{tabular}{llc}
Observable & Ensemble & Estimate\\ \hline
$O(3)$ critical anisotropy $\tilde h_*$ & $H_{\rm aniso}$, \cref{eq:H_aniso} ($L\le128$, $L_z=8L$) & $-9.3(1)$\\
$O(3)$ critical spin dimension $\Delta_\phi$ on $\D_c$ & $H_{\rm aniso}$, \cref{eq:H_aniso} ($L\le128$, $L_z=8L$) & $0.113(5)$\\
$O(3)$ domain-wall dimension $\Delta_W$ & $H_{\rm Ising}$, \cref{eq:H_ising} ($L\le192$, $L_z=8L$) & $1.187(8)$\\
$O(3)$ domain-wall dimension $\Delta_W$ & $H_{\rm aniso}$, \cref{eq:H_aniso} ($\tilde h=-20$, $L\le128$, $L_z=8L$) & $1.19(1)$\\
$O(3)$ endpoint dimension $\Delta_E$ & $H_\ell$, \cref{eq:H_seg} ($L\le128$, $L_z=L$) & $0.157(5)$\\ \hline
$O(1)$ domain-wall dimension $\Delta_W$ & $H_{\rm Ising}$, \cref{eq:H_ising} ($L\le64$, $L_z=8L$) & $0.82(1)$\\
$O(1)$ endpoint dimension $\Delta_E$ & $H_\ell$, \cref{eq:H_seg} ($L\le128$, $L_z=L$) & $0.107(3)$
\end{tabular}
\end{ruledtabular}
\end{table}

\end{document}